\documentclass[preprint,12pt]{elsarticle}

\usepackage{graphicx}
\usepackage[table]{xcolor}
\usepackage{hyperref}
\usepackage{booktabs}
\usepackage{longtable}
\usepackage{tabularx}
\usepackage{subcaption}
\usepackage{balance}
\usepackage{orcidlink}
\usepackage[skins]{tcolorbox}
\usepackage{tikz}
\usepackage{pgf-pie}
\usepackage{pgfplots}
\pgfplotsset{compat=1.8}
\usepgfplotslibrary{statistics}

\hypersetup{
    colorlinks=true,
    linkcolor=blue,
    anchorcolor=blue,
    filecolor=blue,
    citecolor=blue,
    urlcolor=blue
}

\newcommand{\tname}{\textsc{R-DLD}}

\newcommand{\myparagraph}[1]{\vspace{0.5ex}\noindent \textbf{#1. }}

\newcommand{\etal}{{\em et al.\/}}

\newcommand{\totalNumAppsAnalyzed}{77}

\newcommand{\totalhoras}{350}

\newcommand{\totalNumWarnings}{3,589}

\newcommand{\totalNumTrueBugs}{2,160}
\newcommand{\totalNumFalseAlarm}{1,429}
\newcommand{\totalBugsWithoutDuplication}{341}
\newcommand{\totalBugsWithoutDuplicationNotArchived}{336}

\newcommand{\percentualDeTrueBugsTotal}{60.2\%}
\newcommand{\percentualDeFalseAlarmTotal}{39.8\%}

\newcommand{\perctPropertyTotalTrueBug}{18.4\%}
\newcommand{\perctSnapTotalTrueBug}{9.7\%}
\newcommand{\perctBothTotalTrueBug}{71.9\%}

\newcommand{\perctPropertyTotalFalseAlarm}{2.0\%}
\newcommand{\perctSnapTotalFalseAlarm}{52.8\%}
\newcommand{\perctBothTotalFalseAlarm}{45.2\%}

\newcommand{\proporcaoTrueBugGeral}{1.38}
\newcommand{\proporcaoTrueBugWithoutAnima}{6}

\newcommand{\coberturaPriQuartil}{40\%}
\newcommand{\coberturaMediana}{70\%}
\newcommand{\coberturaTrueBug}{351}

\newcommand{\issueTotal}{87}
\newcommand{\issueAnswered}{52}

\newcommand{\issuefalhasConfirmadas}{180}

\newcommand{\issueAnsweredPercentage}{58.94\%}

\newcommand{\issueAnsweredAcceptedPercentage}{89.55\%}

\newcommand{\issueAccepted}{47}
\newcommand{\issueAcceptedFix}{18}
\newcommand{\issueAcceptedWontfix}{4}

\newcommand{\issueAcceptedOpen}{25}

\newcommand{\issueRejected}{5}

\journal{}

\begin{document}

\begin{frontmatter}

\title{Towards a Non-invasive Robotic-supported Approach for Data Loss Detection in Android Applications}

\author[inst1]{Davi Freitas\orcidlink{0009-0000-1419-5206}\corref{cor1}}
\ead{dsf3@cin.ufpe.br}

\author[inst1]{Breno Miranda\orcidlink{0000-0001-9608-9393}}
\ead{bafm@cin.ufpe.br}

\author[inst1]{Juliano Iyoda\orcidlink{0000-0001-7137-8287}}
\ead{jmi@cin.ufpe.br}

\address[inst1]{Federal University of Pernambuco,
Recife, Pernambuco, Brazil}

\cortext[cor1]{Corresponding author}

\begin{abstract}

\textbf{Context:}
Maintaining data consistency in mobile applications is essential, as activity restarts—such as those triggered by screen rotations—can lead to user data loss. Existing automated approaches, including DLD and R-DLD, rely on semi-invasive testing methods that require system-level access through debugging tools like ADB or app instrumentation. These dependencies limit their applicability to specific devices and reduce realism in user interaction.

\textbf{Objective:}
This work aims to overcome the limitations of semi-invasive data loss detection by introducing a fully non-invasive, hardware-based framework for Android applications. The goal is to preserve the authenticity of user interaction while maintaining detection accuracy comparable to existing approaches.

\textbf{Method:}
We present a new version of \tname{}, which leverages an industrial robotic arm to reproduce realistic user interactions such as touch gestures, scrolling, and device rotations without system-level access. The oracle was completely redesigned, using an external camera and computer vision techniques that apply similarity and dissimilarity metrics to identify data loss after double rotation events.

\textbf{Results:}
Experimental evaluation on thirty benchmark Android applications showed that the new \tname{} detected 100\% of known data loss cases, matching R-DLD’s performance while operating entirely non-invasively. The results also demonstrate the robustness of the visual oracle against environmental lighting variations.

\textbf{Conclusion:}
The new \tname{} represents a significant advancement in realistic, non-invasive testing for mobile applications. By eliminating the need for ADB or instrumentation, it broadens the applicability of automated data loss detection and establishes a foundation for future research in vision-based, robotics-supported testing.

\end{abstract}


\end{frontmatter}

\section{Introduction}
\label{sec:introduction}

Data consistency in mobile applications is a persistent challenge in Android development. Due to the platform’s event-driven lifecycle, activities may be destroyed and recreated during configuration changes such as screen rotations, language changes, or interruptions by incoming calls. These events can inadvertently cause the loss of user or system data—a defect known as data loss~\cite{DLD}.
This issue directly affects user experience and application reliability, especially in critical scenarios such as filling out forms, managing user sessions, or processing transactions. Detecting these defects is non-trivial, as they often occur only under specific state transitions of the application lifecycle.

Automated testing tools like Robotium~\cite{Robotium}, Appium~\cite{Appium}, UIAutomator~\cite{UIAutomator}, and the Android Debug Bridge (ADB)~\cite{ADB} enable developers to reproduce user interactions and lifecycle events to detect such issues.
However, these approaches rely on instrumentation or debugging interfaces, which introduce additional dependencies and may interfere with the natural behavior of the application~\cite{AxizBlackBoxAutomation}.
Studies have shown that instrumented or simulated environments can mask defects observable only on real devices, leading to inconsistencies and false negatives in test outcomes~\cite{FaceAuthentication, JitterReduction, IsomorphicGUI}.

Moreover, as Android continues to strengthen its security model, access to internal interfaces such as UI hierarchies, screenshots, and system-level events has become increasingly restricted, further limiting the applicability of traditional automated testing techniques in realistic settings.

To overcome these limitations, recent research has explored robotic-based testing approaches that reproduce human interactions on physical devices.
Robots can perform gestures such as tapping, scrolling, and rotating with high precision and repeatability, allowing fully black-box testing without system-level access~\cite{AxizBlackBoxAutomation, RoScript, RobotDedicated}.

While robotic execution significantly improves realism during test execution, most existing robotic testing frameworks still depend on internal observation mechanisms—such as screenshots, accessibility services, or UI hierarchies—to implement their test oracles. As a result, these approaches remain partially invasive and cannot be applied in scenarios where internal access is restricted or unavailable.

Riganelli~\etal{}~\cite{DLD} introduced the Data Loss Detector (DLD), a tool designed to detect data loss by simulating screen rotations via ADB commands. Building on this, our previous work~\cite{rdld_2024} proposed Robotic-supported Data Loss Detection (R-DLD), which enhanced DLD by physically executing rotations using a low-cost robotic arm.
This physical execution not only increased realism but also reduced false negatives associated with simulation-based approaches, as it triggered the complete activity destruction and recreation process under real hardware conditions.

Despite these improvements, prior versions of DLD and R-DLD still relied on partial system access for both test execution and oracle evaluation, preventing them from being considered fully non-invasive. In particular, the challenge of detecting data loss solely through external visual observation, under real-world conditions, remains largely unexplored.

In this work, we address this gap by proposing a fully non-invasive evolution of R-DLD—a hardware-based framework that eliminates all system-level dependencies and relies exclusively on physical interaction and external visual perception. An industrial robotic arm reproduces realistic user actions, while a redesigned computer-vision-based oracle analyzes images captured by an external camera to detect data loss after orientation changes.

\begin{table*}[h!]
\centering
{
\caption{Comparison of data loss detection and robotic testing approaches}
\label{tab:comparison_state_of_art}
\resizebox{\textwidth}{!}{
\begin{tabular}{lcccccccc}

\hline
\textbf{Approach} & \textbf{Uses} & \textbf{Instrumen-} & \textbf{Physical} & \textbf{Internal} & \textbf{Oracle Type} & \textbf{Fully Non-} & \textbf{Targets} \\
& \textbf{ADB} & \textbf{tation} & \textbf{Interaction} & \textbf{UI Access} & & \textbf{Invasive} & \textbf{Data Loss} \\
\hline
DLD~\cite{DLD} & Yes & Yes & No & Yes & Screenshot + UI hierarchy & No & Yes \\
DDLDroid~\cite{DDLDroid} & No & Yes & No & Yes & Static analysis & No & Yes \\
iFixDataloss~\cite{iFixDataloss} & Yes & Yes & No & Yes & Hybrid (static + dynamic) & No & Yes \\
RoScript~\cite{RoScript} & No & No & Yes & No & Visual state comparison & Partially & No \\
RoboTest~\cite{RoboTest} & No & No & Yes & No & Visual GUI comparison & Partially & No \\
R-DLD (2024)~\cite{rdld_2024} & Yes & No & Yes & Yes & Screenshot + properties & No & Yes \\
\textbf{\tname{} (This work)} & \textbf{No} & \textbf{No} & \textbf{Yes} & \textbf{No} & \textbf{External visual oracle} & \textbf{Yes} & \textbf{Yes} \\
\hline

\end{tabular}}
}
\end{table*}

Table~\ref{tab:comparison_state_of_art} summarizes the main differences between existing approaches for data loss detection and robotic testing. While prior techniques either rely on system-level access or focus exclusively on robotic execution, none of them provide a fully non-invasive solution combining physical interaction with an external, vision-based oracle specifically designed for data loss detection.

The key contributions of this work are summarized as follows:

\begin{itemize}
\item \textbf{A fully non-invasive, hardware-based framework for Android data loss detection.} We present an evolution of the R-DLD approach that removes all dependencies on debugging tools (e.g., ADB) or software instrumentation. The framework relies exclusively on physical interaction and external observation, preserving the natural execution of the application under test.

\item \textbf{A redesigned computer-vision-based oracle.} We introduce a vision-based oracle that captures the smartphone screen using an external camera and applies similarity and dissimilarity metrics to detect data loss events after double screen rotations. The oracle operates under real-world visual conditions, including lighting variations, reflections, and camera positioning.

\item \textbf{High-precision robotic testing infrastructure.} We demonstrate how millimeter-level control precision and a mechanical touch system ensure consistent, reproducible, and safe interactions with real devices, enabling repeatable testing in realistic conditions.

\item \textbf{Empirical validation and broader applicability.} Experimental evaluation across thirty benchmark applications shows that our new \tname{} framework achieves 100\% detection accuracy for known data loss cases, matching the performance of R-DLD while substantially expanding applicability to scenarios unreachable by semi-invasive approaches.
\end{itemize}

The structure of this article is organized as follows.
Section~\ref{sec:background} provides foundational information on data loss defects in Android applications.
Section~\ref{sec:rdld_invasivo} introduces the invasive, robotics-supported approach for detecting data loss.
Section~\ref{sec:rdld_non-invasive} presents the non-invasive approach for data loss detection.
Section~\ref{sec:threats} discusses potential threats to the validity of this study.
Section~\ref{sec:related} reviews related work and
Section~\ref{sec:conclusion} summarizes the main findings. Finally, we provide details on artifact availability to support replication and independent verification of our results.

\section{Background}
\label{sec:background}
Understanding the foundations of data loss detection in mobile applications is essential to contextualize the motivation for adopting a non-invasive robotic testing approach.
This section reviews the main concepts and techniques that underpin our work. First, we discuss how data loss can occur in Android applications and the limitations of traditional detection methods. Then, we describe the Android Activity lifecycle, highlighting how configuration changes—such as screen rotations—can lead to inconsistent states and loss of user data.
Finally, we examine the Data Loss Detector (DLD), an automated tool that served as the basis for our proposed robotic framework.
\subsection{Data Loss Detection in Non-Invasive Testing}
Detecting data loss in mobile applications presents specific challenges, especially in scenarios involving physical sensors such as Near Field Communication (NFC).
Traditional testing strategies, based on source code analysis or simulated event injection ~\cite{iFixDataloss, DLD}, may be limited when interactions occur at the hardware level, as they may fail to account for aspects such as latency, graphical interface response times, or even failures resulting from how a user interacts with the screen.
Non-invasive methods, which use robots to replicate real human interactions, offer an effective alternative for identifying failures without modifying the software implementation.

\begin{figure}[htb]
    \subfloat[]{{\includegraphics[width=0.24\columnwidth]{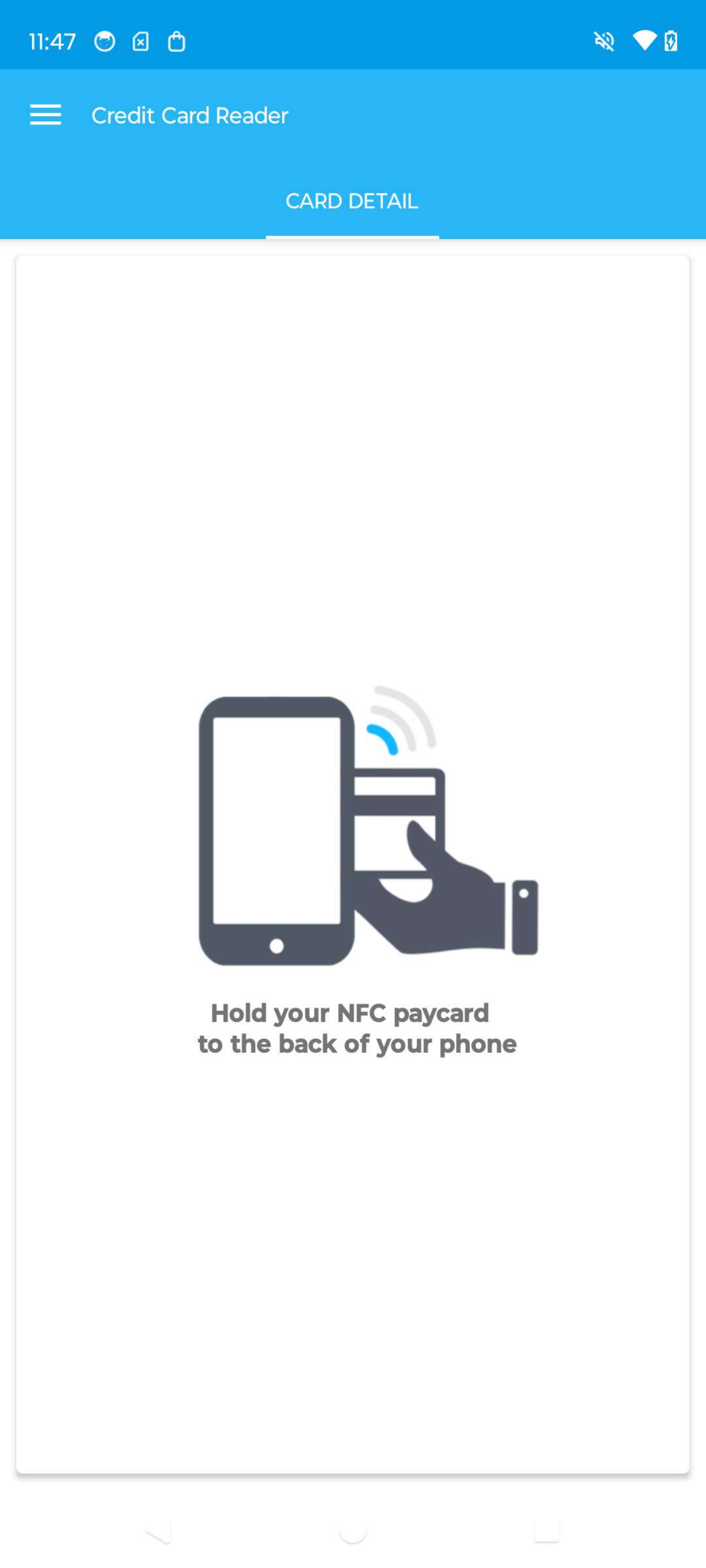} }}%
    \subfloat[]{{\includegraphics[width=0.24\columnwidth]{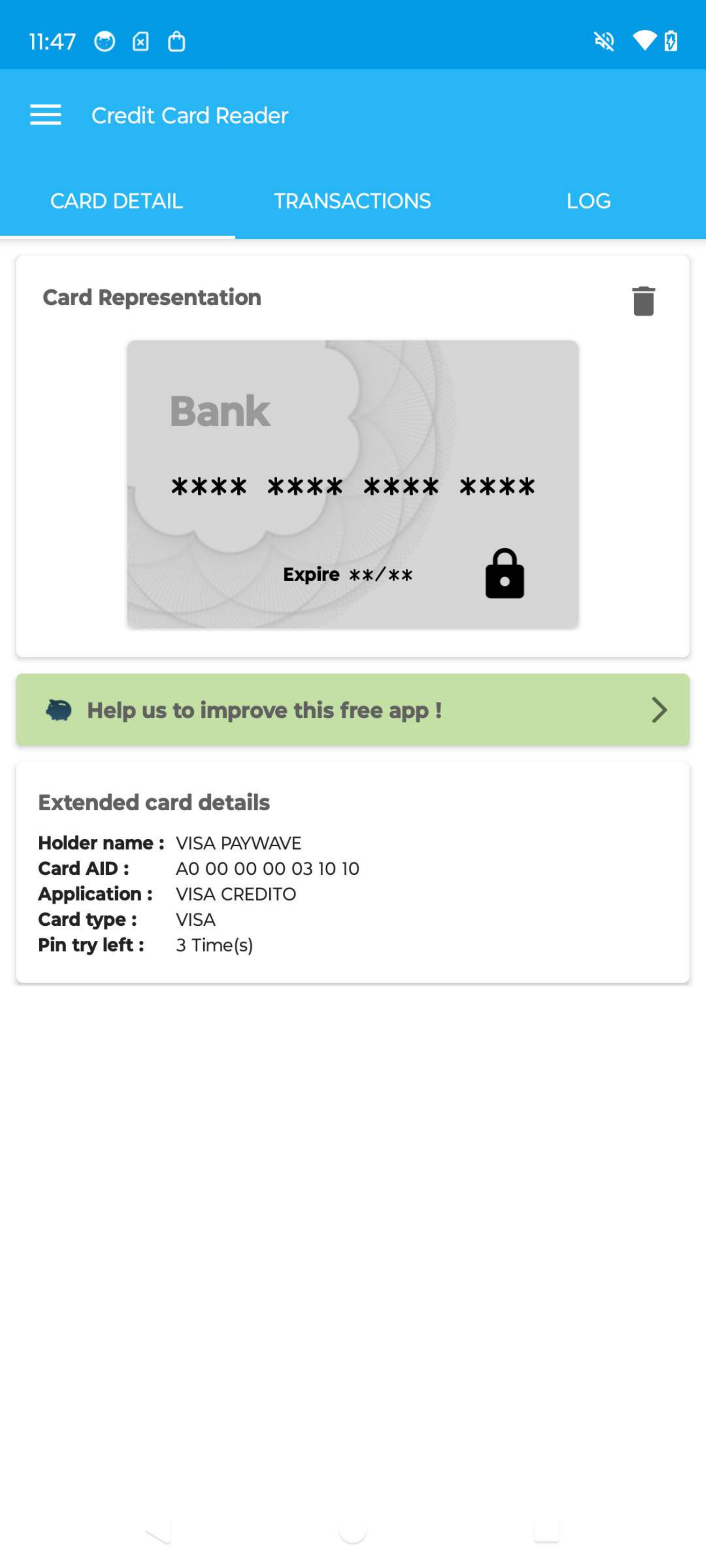} }}%
    \subfloat[]{{\includegraphics[width=0.24\columnwidth]{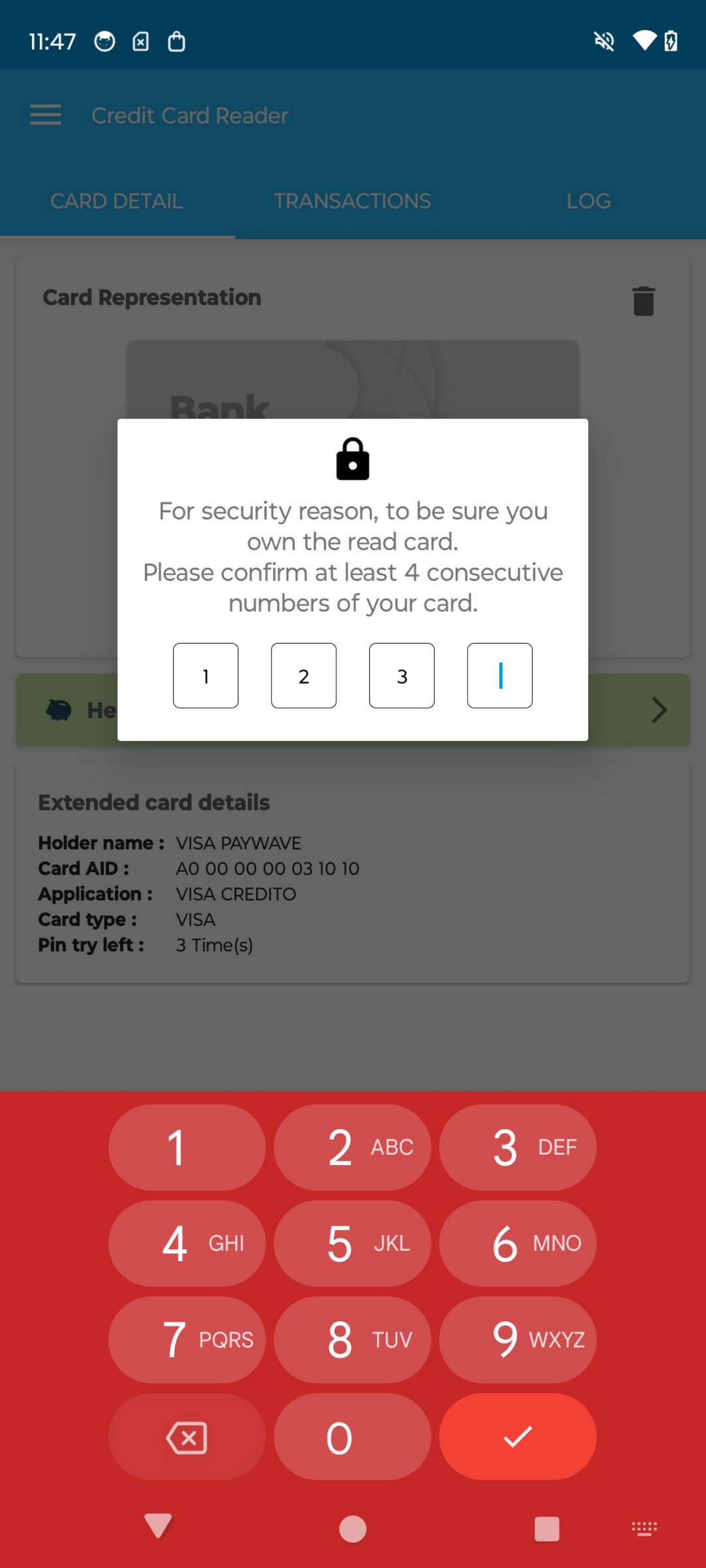} }}%
    \subfloat[]{{\includegraphics[width=0.24\columnwidth]{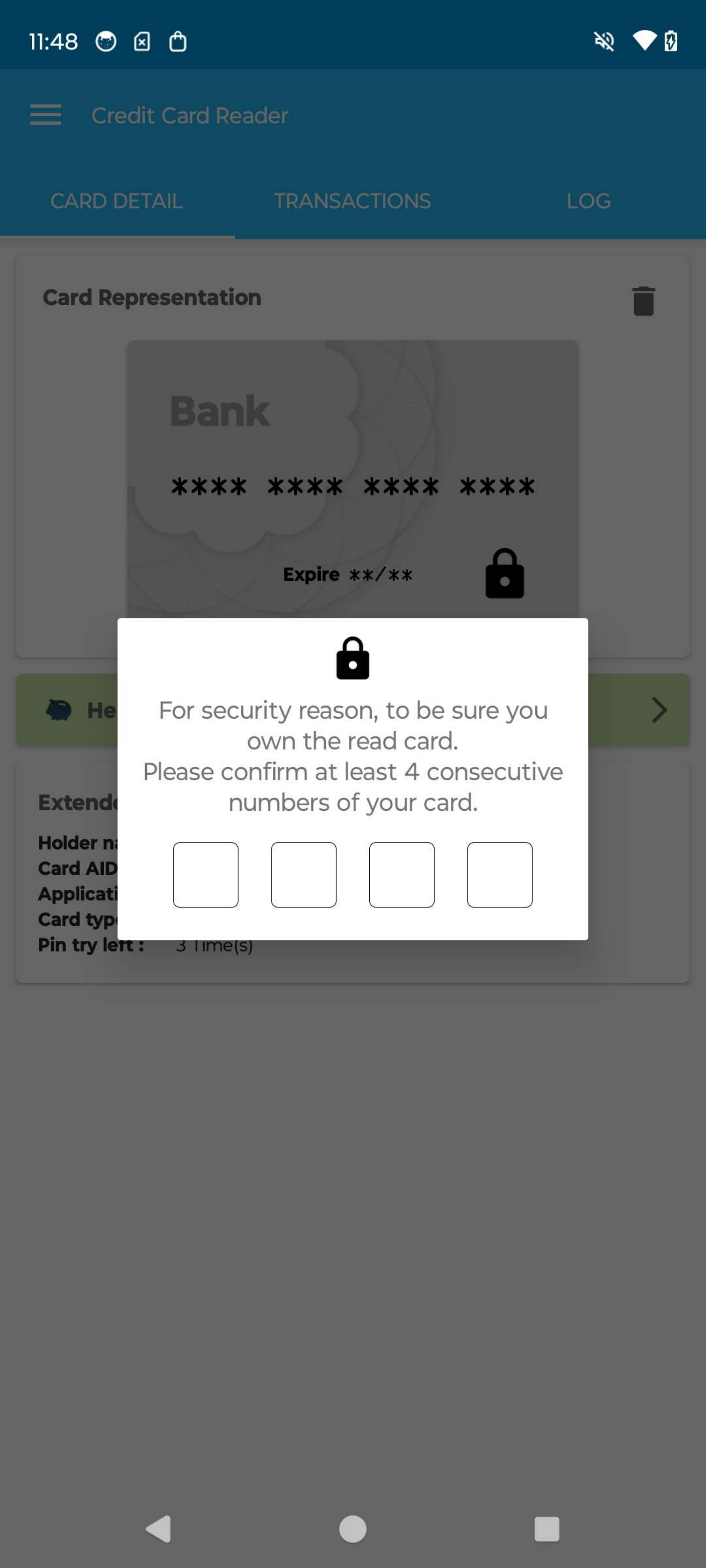} }}%
    \caption{Data loss when unlocking a credit card. (a) Initial setup. (b) Registered card awaiting unlocking. (c) Screenshot before double rotation. (d) Screenshot after double rotation. Text disappears.\label{cartao1}}
\end{figure}

\begin{figure}[htb]
    \subfloat[]{{\includegraphics[width=0.24\columnwidth]{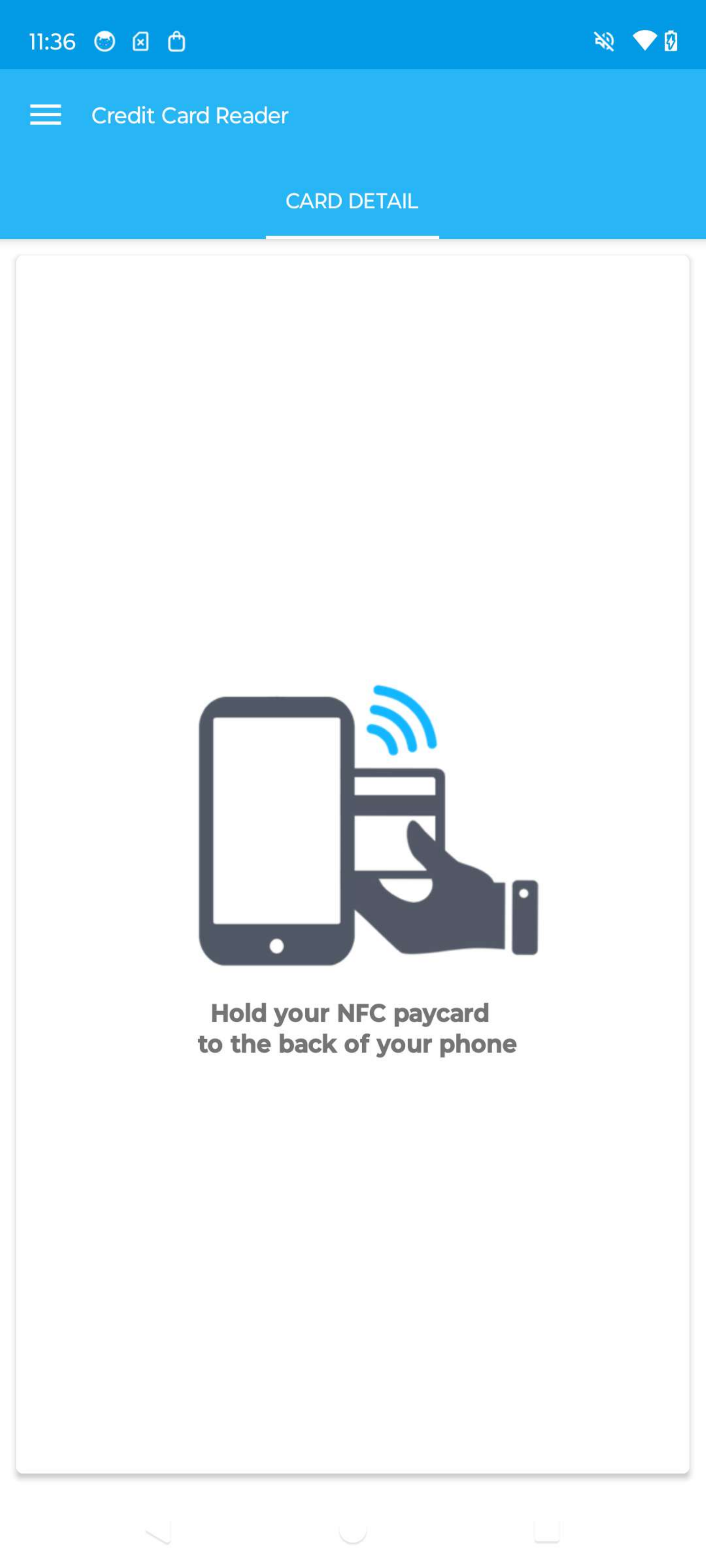} }}%
    \subfloat[]{{\includegraphics[width=0.24\columnwidth]{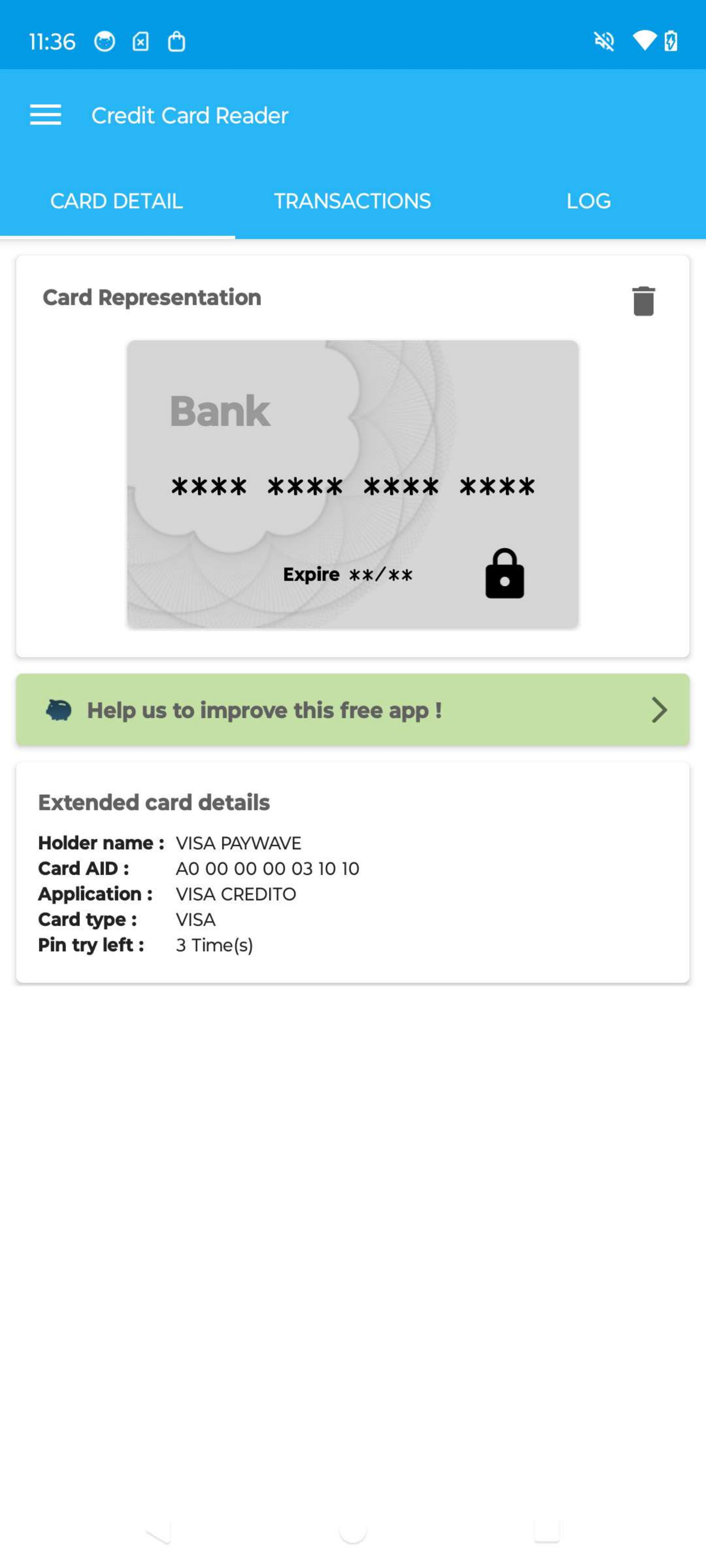} }}%
    \subfloat[]{{\includegraphics[width=0.24\columnwidth]{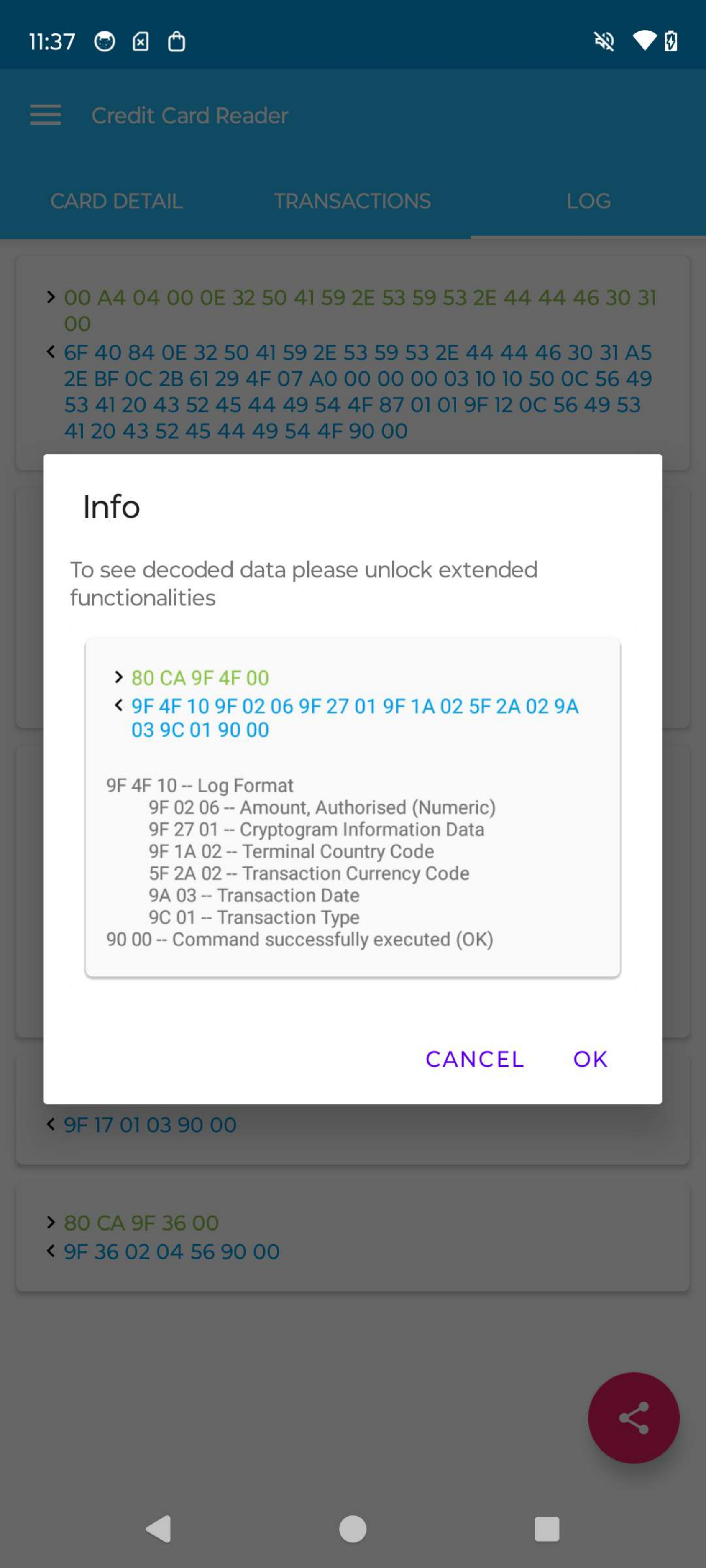} }}%
    \subfloat[]{{\includegraphics[width=0.24\columnwidth]{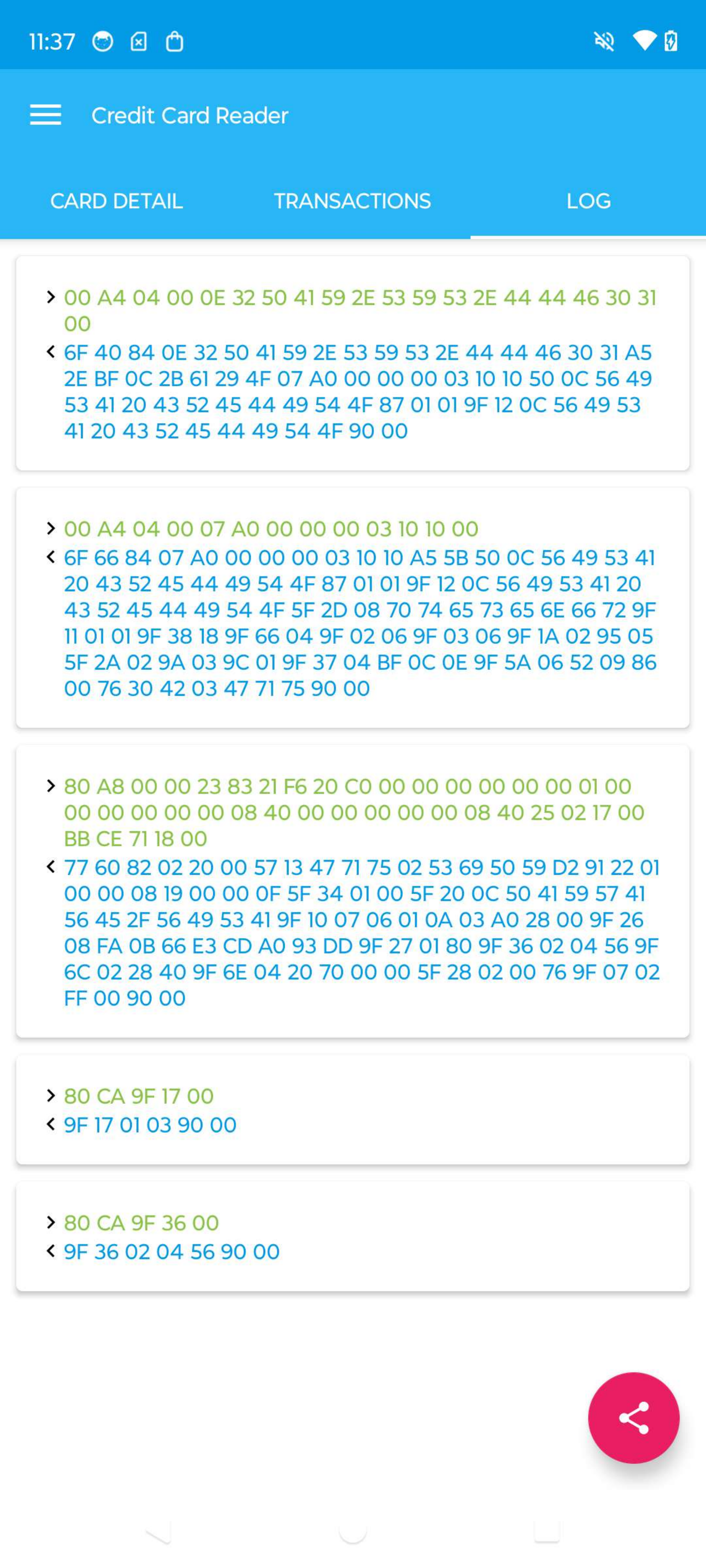} }}%
    \caption{Data loss when accessing credit card logs. (a) Initial setup. (b) Registered card. (c) Log information and screenshot before double rotation. (d) Screenshot after double rotation. The fragment containing card information disappears.\label{cartao2}}
\end{figure}

An illustrative example of this issue occurs during the credit card registration process in Credit Card Reader applications, as shown in Figures~\ref{cartao1} and ~\ref{cartao2}.
Consider a scenario where a user begins registering a physical card using NFC technology. When the smartphone is brought close to the card, the application reads the data and displays an interface for card confirmation and requests its last four digits. However, if during this process, the application loses focus due to a higher-priority event, such as an incoming phone call, a screen rotation, or an alarm, the interface may restart, resulting in data loss. The data typed previously is erased. This scenario cannot be simulated because it involves interactions between distinct devices.

Another example of data loss can be observed in Figure~\ref{cartao2}. This scenario is similar to the previous example but occurs in a different section of the application. The Logs tab displays encoded records of system transactions and, upon selecting an option, the user receives a message with instructions for decoding them. However, if the application is sent to the background during this process, the message is lost, characterizing a data loss event. To test this functionality realistically, a physical interaction between the smartphone and an NFC card is required.

This type of failures can be difficult to identify using conventional simulation-based testing, as it does not allow real interactions with NFC. However, by employing an automated non-invasive testing system, such as a robotic arm that manipulates the device and performs physical interactions with the screen and sensors, it is possible to systematically reproduce this behavior and assess its recurrence. This method not only ensures failure detection in realistic scenarios but also allows for repeated testing without interfering with the internal functioning of the application.

Non-invasive testing enables the identification and mitigation of these issues without modifying the source code or resorting to solutions that could alter the natural behavior of the software.

\subsection{The Activity Lifecycle in Android Devices}

An Activity is a module of an Android app that takes care of the screen and how the user sees it and interacts with it. Understanding the lifecycle of an Activity is essential to ensure application stability and prevent critical issues such as crashes, performance degradation, and data loss -- one of the key concerns addressed in this study~\cite{AndroidDevelopers}.

An Activity follows a well-defined lifecycle, transitioning through different states from launching to termination while triggering specific callbacks at each stage. Most applications consist of multiple activities: a main activity, launched when the app starts, and secondary activities, responsible for configurations, user interactions, or accessing external services.

Among the lifecycle methods, only \texttt{onCreate()} is mandatory; the others depend on the application complexity and behavior. Table~\ref{tab:lifecycle} summarizes the main lifecycle callbacks and their roles.
\begin{table}[htbp]
    \caption{Android Activity Lifecycle Callbacks}
    \label{tab:lifecycle}
    \begin{center}
    \setlength{\tabcolsep}{8pt}
    \begin{tabularx}{\columnwidth}{@{}lX@{}}
        \toprule
        \textbf{Callback} & \textbf{Purpose} \\
        \midrule
        \texttt{onCreate()}  & Initializes the activity. Loads UI components and restores saved state. \\
        \texttt{onStart()}   & Makes the activity visible to the user. \\
        \texttt{onResume()}  & The activity is in the foreground and interactive. \\
        \texttt{onPause()}   & Saves transient data and releases temporary resources. Avoid heavy tasks. \\
        \texttt{onStop()}    & The activity is no longer visible. Good for persisting state. \\
        \texttt{onRestart()} & Called before returning to the foreground. \\
        \texttt{onDestroy()} & Cleans up resources before the activity is removed from memory. \\
        \bottomrule
    \end{tabularx}
    \end{center}
\end{table}

\subsubsection*{Lifecycle Events and Data Loss Risk}
A key aspect of the Activity lifecycle is how state is managed during configuration changes, such as screen rotations. If an Activity is recreated without properly saving its state, user-entered data can be lost. This issue is particularly common in stop-start events, where the system calls \texttt{onDestroy()} and subsequently \texttt{onCreate()} without restoring the previous state.

One of the main triggers for stop-start events is a configuration change, such as switching between portrait and landscape orientations. In such cases, the system destroys and recreates the Activity to apply the new layout configuration. If developers do not properly handle state persistence mechanisms, such as \texttt{onSaveInstanceState()} or ViewModels, input fields, selections, and other dynamic elements may be reset to their default values, leading to data loss.

\subsection{Invasive Approach for Data Loss Detection}
\label{sec:dld}

The Data Loss Detector (DLD)~\cite{DLD} is an automated testing tool designed to identify data loss in Android applications caused by activity restarts, such as those triggered by screen rotations. It operates on top of DroidBot~\cite{DroidBot}, a black-box input generator that explores the user interface without requiring source code or instrumentation.

DLD performs systematic double rotations via ADB commands to force the destruction and recreation of activities. It captures screenshots and UI properties before and after these rotations, comparing them through a dual-oracle strategy—one based on visual differences between screenshots and another based on discrepancies in the UI hierarchy. Any detected mismatch indicates potential data loss.

To enhance detection accuracy, DLD integrates model-based exploration, probabilistic action selection, and automated event generation (e.g., touch, text input, scroll). Despite its effectiveness, DLD’s reliance on ADB commands and internal UI data extraction makes it a invasive approach, limiting its applicability to devices that allow system-level access.

\section {\tname{}: A Robotic Extension of the Data Loss Detector}
\label{sec:rdld_invasivo}

The \tname{} represents the first step toward transitioning the Data Loss Detector (DLD) into a robotic testing framework. While the original DLD was entirely software-based and executed on Android Virtual Devices (AVDs), its reliance on simulated rotations through ADB commands limited the realism of testing conditions.
To overcome this limitation, we restructured the tool to incorporate physical interactions with real devices, enabling a more faithful representation of user behavior during orientation changes.

This reformulation introduced a robotic mechanism capable of executing real device rotations synchronized with DLD’s testing flow. The main goal was to reduce biases introduced by emulation and software-level orientation commands while preserving automated, repeatable testing conditions.
The robotic version of DLD, named \tname{}, served as a bridge between purely invasive software testing and the non-invasive robotic approach presented in later sections. It enabled the evaluation of data loss detection in real-world environments, accounting for the physical constraints and variability of actual devices.

\subsection{Robotic Infrastructure}
\label{sec:robotic_infrastructure}

The robotic infrastructure of \tname{} was built using accessible and open hardware components to allow reproducibility and precise control of device rotations. It was implemented on the Arduino platform and comprised an Arduino UNO board, a NEMA 17 stepper motor, a DRV8825 motor driver, and a custom-designed chassis equipped with a smartphone clamp. This setup enabled controlled rotation among the four standard device orientations: Portrait, Inverted Portrait, Left Landscape, and Right Landscape.

A serial communication interface connected the robotic module to the DLD execution environment. Through this interface, orientation change requests issued by DLD were intercepted and forwarded to the robotic system, ensuring synchronized physical movement of the smartphone. The addition of the \texttt{-robot} parameter allowed the DLD test scripts to seamlessly integrate robotic rotations without requiring manual intervention.

This infrastructure marked a key milestone in the evolution of DLD toward physical interaction and laid the foundation for subsequent non-invasive developments of R-DLD.

\subsection{Research Questions in the Replication Study}
\label{sec:research_questions_replication}

The original evaluation of DLD~\cite{DLD} was conducted using a virtual device (AVD), which disregarded potential interference from hardware sensors, connectivity variations, memory constraints, and processing power differences. While this provided a controlled environment, it also limited the realism of the testing conditions.

In our conceptual replication study~\cite{rdld_2024}, we introduced a different approach by incorporating the \tname{} robotic infrastructure to perform physical rotations on a real smartphone. This setup aimed to reduce the invasiveness of simulation-based testing and provide more representative results regarding data loss behavior in real-world conditions.

While the original DLD study also compared its results with ALARic~\cite{alaric} and QUANTUM~\cite{quantum}, our focus was not on benchmarking against previously evaluated competitors. Instead, we centered our analysis on refining the effectiveness of data loss detection through physical device interactions. From the original research questions by Riganelli~\etal{}~\cite{DLD}, we derived three key questions guiding our replication study~\cite{rdld_2024}:
\begin{itemize}
\item [\textbf{RQ1}] What is the relationship between True Bugs and False Alarms identified by the \tname{} infrastructure?
\item [\textbf{RQ2}] Does the detection of data loss maintain the same proportion observed in DLD for the \textit{screenshot-based} and \textit{property-based} oracles?
\item [\textbf{RQ3}] How relevant is data loss to developers today?
\end{itemize}

RQ1 examined whether the proportion of True Bugs and False Alarms identified by \tname{} aligned with the findings from the original DLD evaluation~\cite{DLD}.
RQ2 investigates whether the behavior of the two types of oracles remained consistent under the new testing conditions, considering differences in tested applications, the use of a real device, and physical orientation changes.
Finally, RQ3 aims to assess developers perspectives on data loss issues, evaluating whether they still consider such flaws significant and whether they actively seek to fix them.

The results from this replication study served as a foundation for our current refinements in R-DLD. In particular, we transitioned from a small robotic infrastructure to a more automated and precise setup using an industrial robotic arm. This further reduced invasiveness and increased repeatability for future testing and experiments.

\subsection{Methodology}
\label{sec:methodology_invasive}

The selection of applications for our first experiment~\cite{rdld_2024} followed a systematic process to ensure that the tests were applied to a relevant set of applications from F-Droid, an open-source Android app store. Initially, web scraping was used to collect information on 3,631 applications, including their name, description, Android version, and links to the repository and compiled file. After removing duplicate entries and broken links, 2,461 applications remained.

Subsequently, the \texttt{AndroidManifest.xml} of each application was analyzed to identify screen orientation restrictions. Applications with a complete orientation lock were discarded, while those with partial orientation restrictions were given reduced priority.

After applying these criteria, 1,899 applications were selected as candidates. Finally, for the execution of the tests, a random subset of 77 applications was chosen from this total that represented various categories within the F-Droid repository.

\subsection{Execution}
The selected applications were subjected to \tname{}, using the same number of events per app, namely 2,250, as in the DLD evaluation~\cite{DLD}. However, unlike previous experiments conducted in an emulator, this study introduced real device rotations, aiming to uncover genuine defects across a broader set of applications.

The execution was fully automated to run continuously, accounting for installation and uninstallation times on an Android smartphone. And the experiment was conducted on a Motorola Moto G30 (4GB RAM, 128GB storage, 1600×720 resolution, Android 11). Several initial device configurations were applied to ensure consistent execution, including the installation of a Null Keyboard to prevent interference from on-screen keyboards.

Each app underwent 2,250 events, with the execution time averaging 4.5 hours per application --- 50\% longer than the previous DLD study due to differences between AVDs and real devices. The additional time was not related to the robotic rotation but rather the inherent processing differences between emulated and real environments.

The experiment generated \totalNumAppsAnalyzed{} reports, averaging 192 rotations, 82 detected data losses, 71\% activity coverage, and 18.5\% fatal exceptions per application. These reports are included in the replication package (see Section~\ref{sec:data}). The total computational processing time across all applications amounted to \totalhoras{} hours.

\subsection{Evaluation and Reporting of Data Losses}

Each report was manually reviewed to classify alerts as True Bugs (confirmed data loss) or False Alarms (benign changes). A False Alarm occurs when visual differences between screenshots, such as animations, blinking cursors, timers, or transient messages (e.g., toasts) are confused with bugs (a double rotation is always expected to preserve the screen image before and after the double rotation).

False Alarms were more prevalent in data losses detected via screenshot. Some False Alarms also resulted from application crashes that led to unexpected closures rather than actual data loss.

A True Bug was classified when a variable was destroyed, reset, or assigned a default value upon an orientation change. In screenshot-based detection, True Bugs manifested as disappearing UI fragments, missing text or messages, state loss in UI elements, or unintended color changes. These issues were always associated with significant differences in the view state between screenshots.
All confirmed True Bugs were reported to developers via issue tracking systems. Each issue included:
\begin{itemize}
    \item A problem description
    \item Steps to reproduce the bug
    \item Expected behavior
    \item Device model and application version
    \item Screenshots and other artifacts generated by \tname{}
\end{itemize}

\subsection{Analysis and Discussion of Results}

In our replication study, we analyzed \totalNumAppsAnalyzed{} applications using the \tname{} infrastructure, with an average execution time of 4.5 hours per application. A total of \totalNumWarnings{} data losses alerts were generated and subsequently evaluated. Among the analyzed applications, six did not produce any alerts, while another six reported alerts that were later classified as False Alarms.

\subsubsection*{\textbf{RQ1: True Bugs and False Alarms identified by the \tname{} infrastructure}}
\label{RQ1.1}

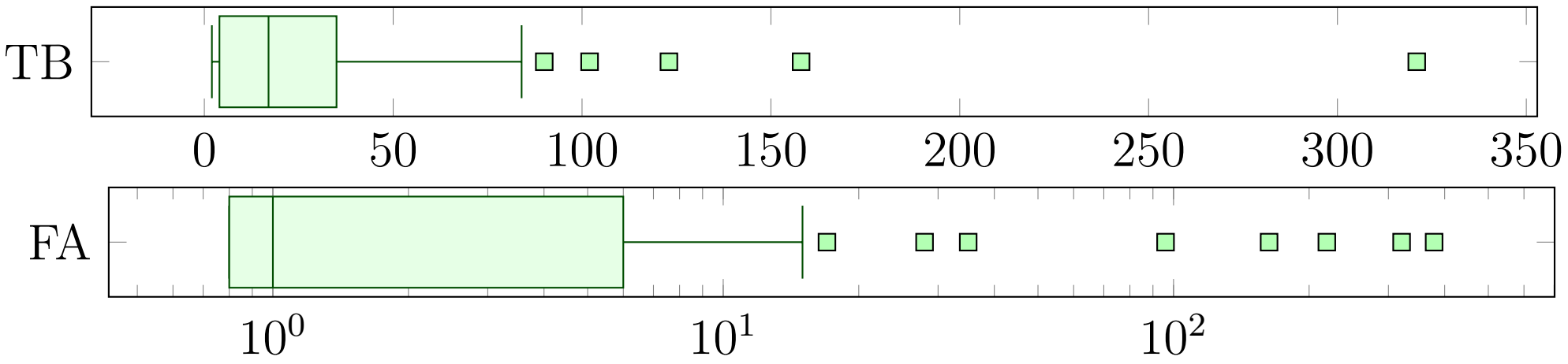
\begin{figure}[htb]
    \begin{subfloat}{}
        \centering
        \begin{tikzpicture}
        \begin{axis}[
            width=\columnwidth,
            height=2.5cm,
            boxplot/draw direction=x,
            ytick={1},
            yticklabels={TB\label{graphics_true_and_false_bug_tb}},
            ]
            \addplot+[
                boxplot prepared={
                    median=17,
                    upper quartile=35,
                    lower quartile=4,
                    upper whisker=84,
                    lower whisker=2,
                    box extend=0.4,
                },
                fill=green!10,
                draw=green!30!black,
            ] coordinates {};

            \addplot+[only marks, mark options={fill=green!30, draw=black}]coordinates{
                (90, 1)
                (102, 1)
                (123, 1)
                (158, 1)
                (321, 1)
            };
        \end{axis}
    \end{tikzpicture}

    \end{subfloat}

    \begin{subfloat}{}
        \centering
        \begin{tikzpicture}
        \begin{axis}[
            width=\columnwidth,
            height=2.5cm,
            boxplot/draw direction=x,
            xmode=log,
            ytick={1},
            yticklabels={FA\label{graphics_true_and_false_bug_fa}},
        ]
            \addplot+[
                boxplot prepared={
                    median=1,
                    upper quartile=6,
                    lower quartile=0.8,
                    upper whisker=15,
                    lower whisker=0.8,
                    box extend=0.4,
                },
                fill=green!10,
                draw=green!30!black,
            ] coordinates {};

            \addplot+[only marks, mark options={fill=green!30, draw=black}] coordinates {
                (17, 1)
                (28, 1)
                (29 1)
                (35, 1)
                (96, 1)
                (163, 1)
                (219, 1)
                (321, 1)
                (379, 1)
            };
        \end{axis}
    \end{tikzpicture}

    \end{subfloat}
   \caption{Distribution of True Bugs and False Alarms \label{graphics_true_and_false_bug}}
\end{figure}

Manual analysis determined that \totalNumTrueBugs{} (\percentualDeTrueBugsTotal{}) alerts were classified as True Bugs, whereas \totalNumFalseAlarm{} (\percentualDeFalseAlarmTotal{}) were categorized as False Alarms. The distribution of True Bugs and False Alarms is depicted in Figure~\ref{graphics_true_and_false_bug}.

Notably, nine applications exhibited outliers in their False Alarm counts, with four generating more than 100 False Alarms due to animations that interfered with the screenshot-based oracle (see Table~\ref{tab_outliers}).
\begin{table}[htb]
    \caption{Analysis of outlier observations}
    \label{tab_outliers}
    \setlength{\tabcolsep}{8pt}
    \begin{center}
        \begin{tabular}{lrrl}
        \toprule
             \textbf{Application} & \textbf{TB}& \textbf{FA} & \textbf{Diagnosis}\\
             \midrule
             Material Files & 97 & 28 & Blinking cursor\\
             Wikipedia & 35 & 28 & Keyboard rendering\\
             VocableTrainer & 20 & 28 & Keyboard rendering\\
             A Time Tracker & 49 & 17 & Time change\\
             Goodtime & 6 & 312 & Clock animation\\
             Moonlight & 45 & 98 & Data loading animation\\
             OpenPods & 0 & 163 & Animation during app usage\\
             Baby Dots & 1 & 379 & App animation\\
             Fiddle Assistant & 18 & 219 & App animation\\
            \bottomrule
        \end{tabular}
    \end{center}
\begin{flushleft}
\scriptsize%
\textit{TB: True Bugs; FA: False Alarms}
\end{flushleft}
\end{table}

\begin{figure}[htb]
    \centering
    \subfloat[All apps]{
    \begin{tikzpicture}
        \pie[radius=1.8, rotate=200, color={blue!30, green!20}]
        {60.2/, 39.8/}
    \end{tikzpicture}
    }%
    \qquad
    \subfloat[Apps without animation]{
    \begin{tikzpicture}
        \pie[radius=1.8, rotate=180, color={blue!30, green!20}, text=legend]
        {85.7/TB, 14.3/FA}
    \end{tikzpicture}
    }%
    \caption{True Bugs (TB) and False Alarms (FA) before and after excluding apps with animations.
\label{graphics_classificacao}}
\end{figure}
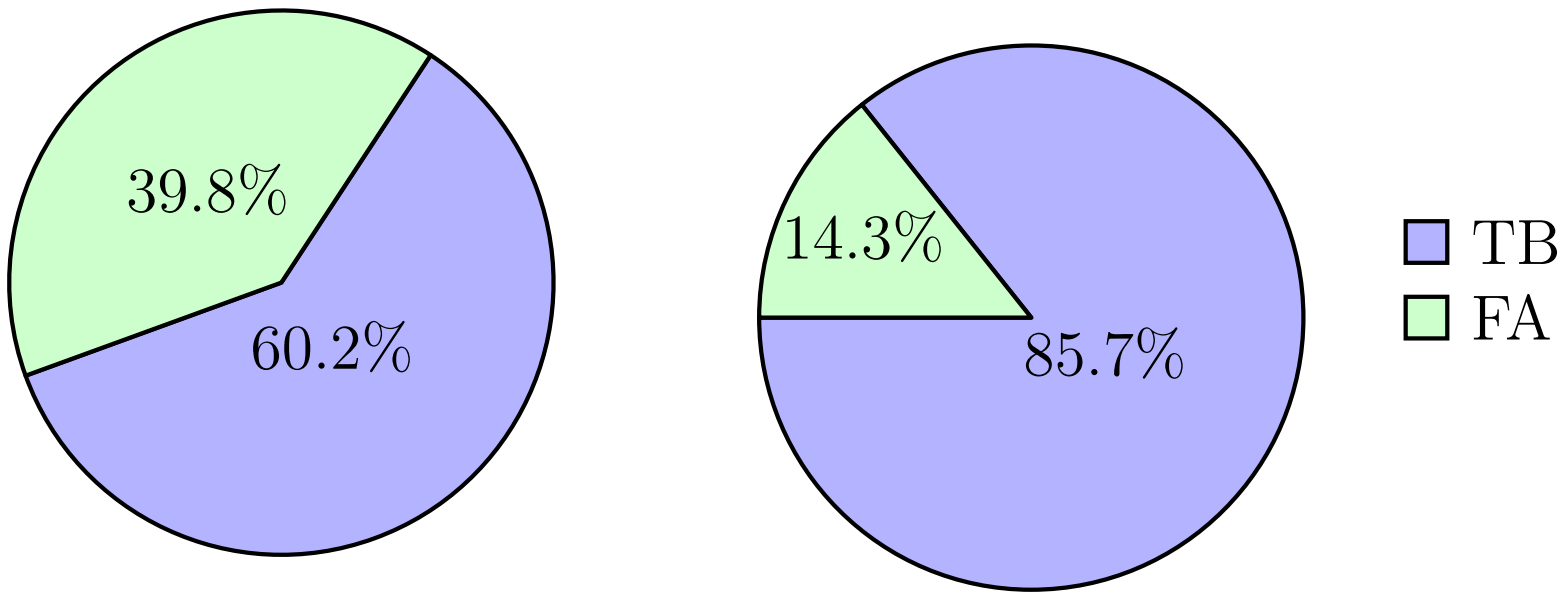

When considering all applications, the overall True Bug-to-False Alarm ratio was \proporcaoTrueBugGeral{}. However, after excluding applications with animations, this ratio increased to \proporcaoTrueBugWithoutAnima{} (see Figure~\ref{graphics_classificacao}), indicating that animations significantly contribute to False Alarm occurrences.

We also analyzed activity coverage throughout the experiment. Most applications achieved coverage above \coberturaPriQuartil{}, with a median coverage of \coberturaMediana{} (see Figure~\ref{graphics_covered}). Even applications with lower coverage detected a non-negligible number of True Bugs (\coberturaTrueBug{}). Additionally, the number of oracle checks (double rotations) varied across applications, with most performing between 145 and 230 checks.
However, the number of oracle checks did not exhibit a direct correlation with the number of True Bugs or False Alarms (see Table~\ref{tab_oraculo}).
\begin{figure}[htb]
        \centering
        \begin{tikzpicture}
        \begin{axis}
            [
            width=\columnwidth*0.9,
            height=2.5cm,
            boxplot/draw direction=x,
            ytick={1},
            yticklabel style={text width=2.4cm, align=center},
            yticklabels={Activity Coverage},
            ]
            \addplot+[
                boxplot prepared={
                    median=66.5,
                    upper quartile=100,
                    lower quartile=40,
                    upper whisker=100,
                    lower whisker=9
                },
                fill=green!10,
                draw=green!30!black,
            ] coordinates {};
        \end{axis}
        \end{tikzpicture}
    \caption{Activity coverage per app.}
    \label{graphics_covered}
\end{figure}
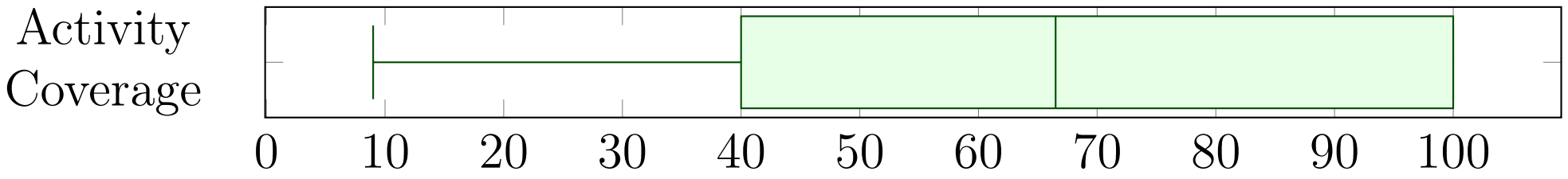
\begin{table}[htbp]
    \caption{Outliers in data loss analysis due to double rotation. }
    \label{tab_oraculo}
\centering
\begin{tabular}{lrrrr}
\toprule
\textbf{Projects} & \textbf{DR} & \textbf{AL} & \textbf{TB} & \textbf{FA} \\
\midrule
Bubble            & 8                                    & 3                              & 3                   & 0 \\
Step-and-height-counter & 12                                   & 12                             & 12                  & 0 \\
Baby dots      & 380                                  & 380                            & 1                   & 379 \\
Compass            & 566                                  & 1                              & 0                   & 1 \\
Mindustry          & 566                                  & 1                              & 1                   & 0   \\
\bottomrule
\end{tabular}
\begin{flushleft}
\scriptsize%
\textit{DR: Double Rotation; AL: Alerts; TB: True Bugs; FA: False Alarms}
\end{flushleft}
\end{table}

\begin{tcolorbox}[top=4pt,left=2pt,right=2pt,bottom=4pt]
\textbf{Response to RQ1:} The \tname{} infrastructure achieved a True Bug-to-False Alarm ratio of \proporcaoTrueBugGeral{} across all applications. Excluding applications with animations improved this ratio to \proporcaoTrueBugWithoutAnima{}, underscoring the impact of animations on False Alarm rates. This ratio is lower than the 4:1 ratio reported in the original DLD study, which may be attributed to differences in the types of applications analyzed.
\end{tcolorbox}

\subsection*{\textbf{RQ2: Comparison with DLD in terms of oracles}}
\label{RQ1.2}

In this study, we compared the performance of the \tname{} infrastructure with the original DLD study in terms of True Bugs and False Alarms identified by the screenshot-based and property-based oracles. The DLD study reported that 73.1\% of True Bugs were identified by both oracles, 17.8\% by the property-based oracle alone, and 9.2\% by the screenshot-based oracle alone. For False Alarms, 73.6\% occurred in both oracles, 21.1\% in the screenshot-based oracle, and 0.1\% in the property-based oracle, with 5.3\% attributed to errors in capturing information due to app update delays.

When analyzing the experiment with all applications, including those with animations, the distribution of True Bugs in our study was similar to the results reported in the DLD study. Specifically, both oracles identified \perctBothTotalTrueBug{} of True Bugs, while the property-based oracle detected \perctPropertyTotalTrueBug{}, and the screenshot-based oracle identified \perctSnapTotalTrueBug{}. However, for False Alarms, the distribution differed significantly from the DLD study. In our results, both oracles identified \perctBothTotalFalseAlarm{} of False Alarms, the property-based oracle detected \perctPropertyTotalFalseAlarm{}, and the screenshot-based oracle accounted for \perctSnapTotalFalseAlarm{}. These findings are illustrated in Figure~\ref{graphics_oracle_true_bug}, which presents the distribution of True Bugs and False Alarms across the oracles.
\begin{figure}[htb]
    \centering
    \subfloat[True Bugs]{
    \begin{tikzpicture}
        \pie[radius=1.8, rotate=90, color={blue!30, green!20, red!30}]
        {71.9/, 9.7/, 18.4/}
    \end{tikzpicture}
    }%
    \qquad
    \subfloat[False Alarms]{
    \begin{tikzpicture}
        \pie[radius=1.8, rotate=60, color={blue!30, green!20, red!30}, text=]
        {45.2/BH, 52.8/SBO, 2/PBO}
        \draw[rotate=55, <-, thick] (1.4,0) -- (1.6,0) node[left] at (2.5,-0.3) {\large 2\%};
    \end{tikzpicture}

    }%
    \begin{flushleft}
    \scriptsize%
    \textit{BH: Both Oracle, SBO: Screenshot-based Oracle, PBO: Property-based Oracle}
    \end{flushleft}
    \caption{True Bugs and False Alarms for the evaluated apps}
    \label{graphics_oracle_true_bug}
\end{figure}

While the distribution of True Bugs was consistent with the DLD study, the proportion of False Alarms differed, particularly in the screenshot-based oracle. This discrepancy may be attributed to the characteristics of the applications analyzed, especially those with animations or delays in rendering. Applications that load data from the internet or have animations may require adjustments to the timing parameters of the oracles to reduce False Alarms.

Despite the higher number of False Alarms, the manual effort for analysis can be mitigated by applying filters to group alerts efficiently, as most False Alarms are related to specific activities and detected by a single oracle.

\begin{tcolorbox}[top=4pt,left=2pt,right=2pt,bottom=4pt]
\textbf{Response to RQ2:} The distribution of True Bugs in \tname{} was similar to the DLD study, both with and without animations. However, significant differences were observed in the distribution of False Alarms, particularly in the screenshot-based oracle. These differences are likely due to the characteristics of the analyzed applications, such as animations and rendering delays. Adjustments to the timing parameters and filtering mechanisms could help reduce False Alarms in future evaluations.
\end{tcolorbox}

\subsection*{\textbf{RQ3: Relevance of Data Loss Bugs to Developers}}

After manually analyzing all \totalNumWarnings{} warnings and classifying them as True Bugs and False Alarms, we identified that many warnings were duplicated, often reporting the same failure with minor variations. Grouping similar failures resulted in a total of \totalBugsWithoutDuplication{} unique bugs. Of these, 5 failures were not reported due to their association with archived projects (Bubble and TrebleShot). The remaining \totalBugsWithoutDuplicationNotArchived{} bugs were reported to developers by opening issues on their respective GitHub repositories. In total, \issueTotal{} issues were created to report these bugs. Each issue provided detailed context, including concepts of the Android activity lifecycle, the data loss problem, the \tname{} detection technique, and possible solutions from the Android documentation. Additionally, the issues included steps to reproduce the bug, expected results, configuration environment, and artifacts such as screenshots before and after double rotation, changed properties, and touchscreen taps.

At the time of writing, \issueAnswered{} issues (\issueAnsweredPercentage{} of the total) have been addressed by developers. Among these, \issueAccepted{} issues (\issueAnsweredAcceptedPercentage{} of the addressed issues) received positive feedback, indicating a developer interest in resolving the reported data loss bugs. A detailed breakdown of the issue statuses is available in our replication package.

Developers provided both positive and negative feedback on the reported issues. On the positive side, \issueAcceptedFix{} issues were resolved by project members, often promptly when the bug affected essential application features. In one case, the developer had already fixed the bugs in a newly restructured version of the application. Additionally, \issueAcceptedOpen{} issues were acknowledged but left open for future resolution, while \issueAcceptedWontfix{} issues were acknowledged as relevant but were not prioritized for fixing. On the negative side, \issueRejected{} issues were rejected due to the perceived low probability of user reproduction, attribution to Android itself, or project abandonment.

\begin{tcolorbox}[top=4pt,left=2pt,right=2pt,bottom=4pt]
\textbf{Response to RQ3:} A total of \totalBugsWithoutDuplication{} unique bugs were reported across \issueTotal{} issues. Of these, \issueAnswered{} (\issueAnsweredPercentage{}) issues received developer responses, with \issueAccepted{} issues confirming the relevance of the data loss bugs. These accepted issues correspond to \issuefalhasConfirmadas{} bugs, representing \issueAnsweredAcceptedPercentage{} of the addressed bugs. This demonstrates that the data loss problem is relevant to developers, as evidenced by their acknowledgment and efforts to resolve the reported issues.
\end{tcolorbox}

\section{Robotic Data Loss Detection (R-DLD): a Non-Invasive Approach}
\label{sec:rdld_non-invasive}

\tname{} has proven effective in detecting data loss in mobile applications by exploring events triggered through physical screen orientation changes. However, its previous implementation relied on automated testing via invasive commands executed directly on the device, which could lead to the omission of bugs due to the artificial nature of simulated interactions such as touches and drags.

To overcome these limitations and enhance methodological robustness, we restructured \tname{} into an advanced non-invasive version. This new approach removes the dependency on direct access to the smartphone’s operating system, enabling testing to be conducted exclusively through external, human-like interactions. By integrating computer vision and a robotic mechanism capable of performing realistic touch gestures and device rotations, this version provides a more natural, flexible, and scalable solution for detecting data loss in mobile applications.

Additionally, the oracle component was completely redesigned to operate under real-world visual conditions. Instead of relying on screenshots obtained via system access, the new oracle analyzes images of the smartphone screen captured by an external camera—subject to variations in lighting, reflections, and camera positioning. To ensure reliable evaluation despite these challenges, we employed similarity and dissimilarity metrics that quantify visual changes between pre- and post-rotation states, enabling robust detection of data loss even in the presence of environmental noise.

\subsection{The Robotic Infrastructure}

\begin{figure}[htb]
    \subfloat[]{{\includegraphics[width=0.49\columnwidth, angle=0]{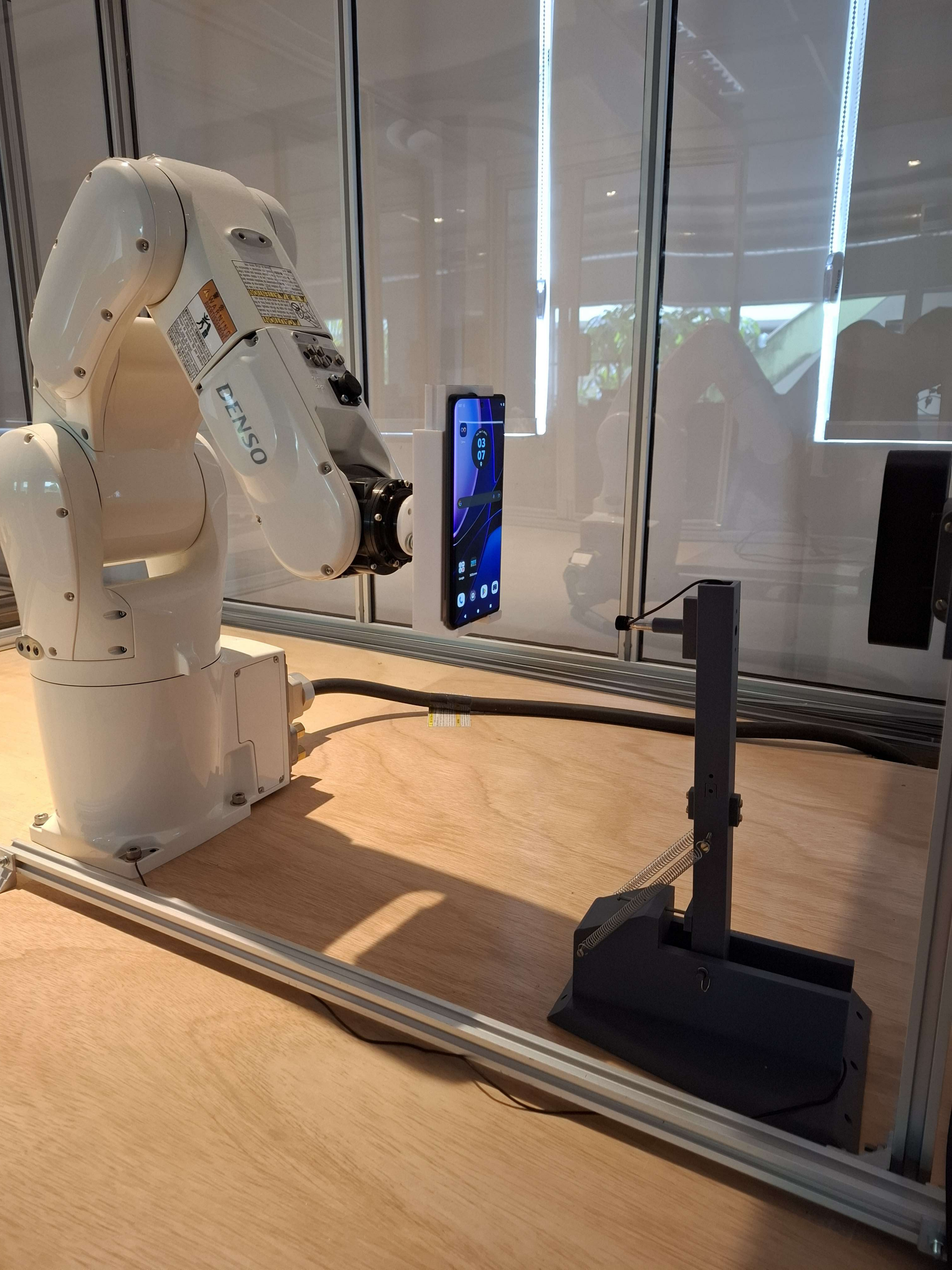} }}%
    \subfloat[]{{\includegraphics[width=0.49\columnwidth, angle=0]{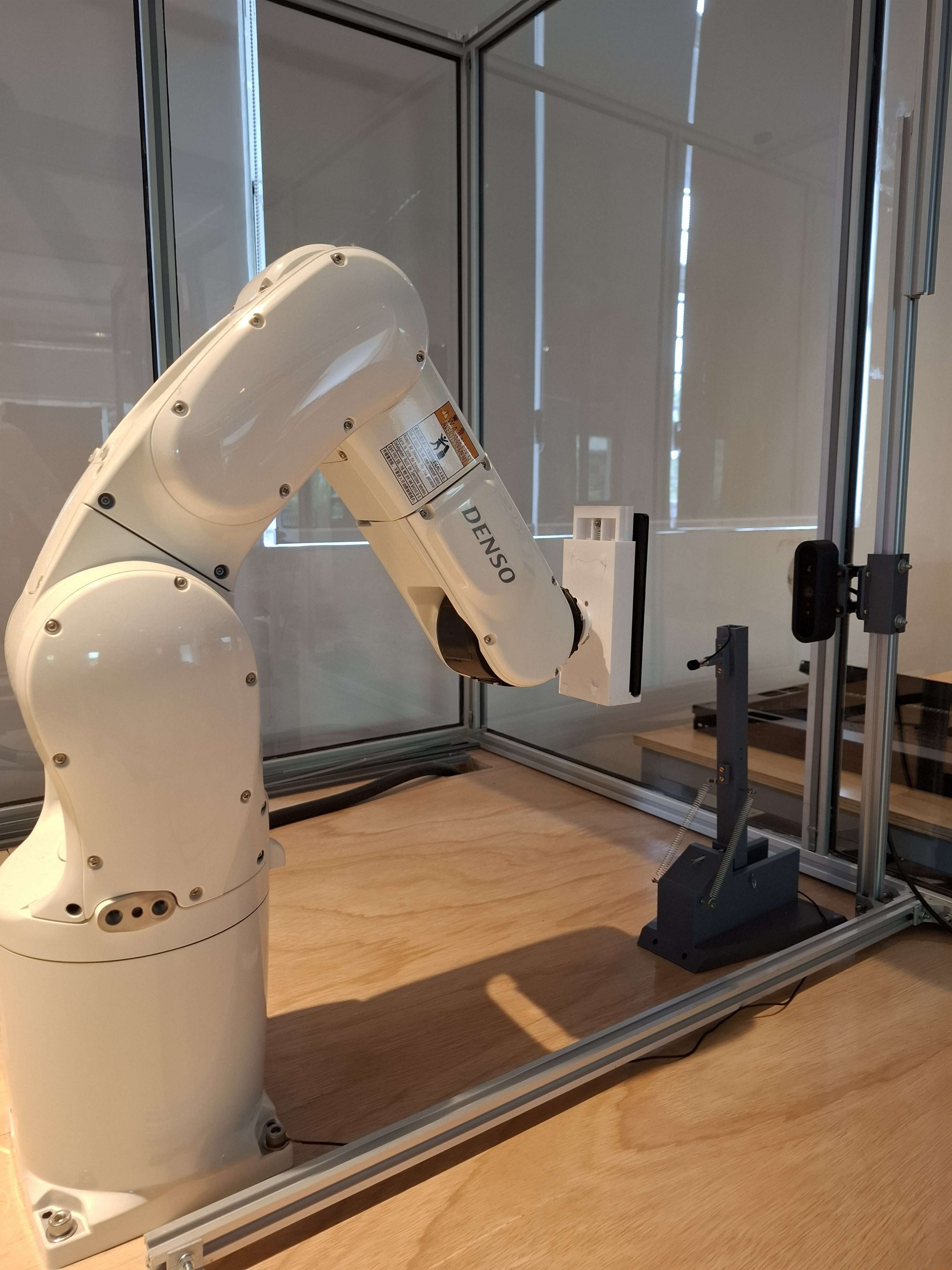} }}%
    \caption{The \tname{} infrastructure.}
    \label{fig:robo_infrastructure}
\end{figure}

The robotic infrastructure of \tname{} (see Figure~\ref{fig:robo_infrastructure}) was designed to provide a non-invasive solution for detecting data loss in mobile devices, such as smartphones. The system comprises a Denso VS50 industrial robot equipped with a retractable vertical-grip claw to hold the smartphone, a retractable support with a mechanical finger to simulate touch interactions, and a Logitech Brio 4K camera for capturing high-resolution images. This combination of hardware enables robust and reproducible testing, simulating real-world usage scenarios.

The \tname{} programming was entirely developed in Python~\cite{Pyhton}, leveraging its flexibility and extensive range of libraries for automation and data processing. For communication and control of the Denso VS50 robot, the middleware ORiN (Open Robot Interface Network)~\cite{orin_2025} was employed. ORiN serves as a standardized software layer that facilitates access and control of robots from different manufacturers. It acts as a common interface, abstracting the complexity of robot communication and simplifying integration with external systems. This approach allows R-DLD to be easily adaptable to other robot models or testing scenarios.

The robot control is managed by the Denso RC8 controller~\cite{rc8_controller}, which continuously monitors the robot performance to ensure millimeter-level precision in movements. Additionally, the controller incorporates advanced safety functionalities, monitors real-time operations and detects potential failures, collisions, or deviations. In case of any issues, the RC8 automatically halts operations in order to ensure the integrity of the device under test and the safety of the environment.

The R-DLD infrastructure integrates high-precision hardware, flexible software, and industrial standards such as ORiN to provide an efficient and non-invasive solution for data loss detection.
The use of an industrial robotic arm in our experiments was motivated by precision, safety, and repeatability requirements rather than by a conceptual dependency on industrial-grade hardware.
The proposed framework is hardware-agnostic at the conceptual level and can be instantiated using alternative robotic platforms or hybrid setups, depending on the requirements of the testing context.
This approach paves the way for new research and developments in the field of automation and mobile device testing. Figure~\ref{fig:robo_infrastructure} presents the non-invasive R-DLD infrastructure.

\subsection{Architecture}

\begin{figure}[htb]
    \centerline{\includegraphics[width=.8\columnwidth]{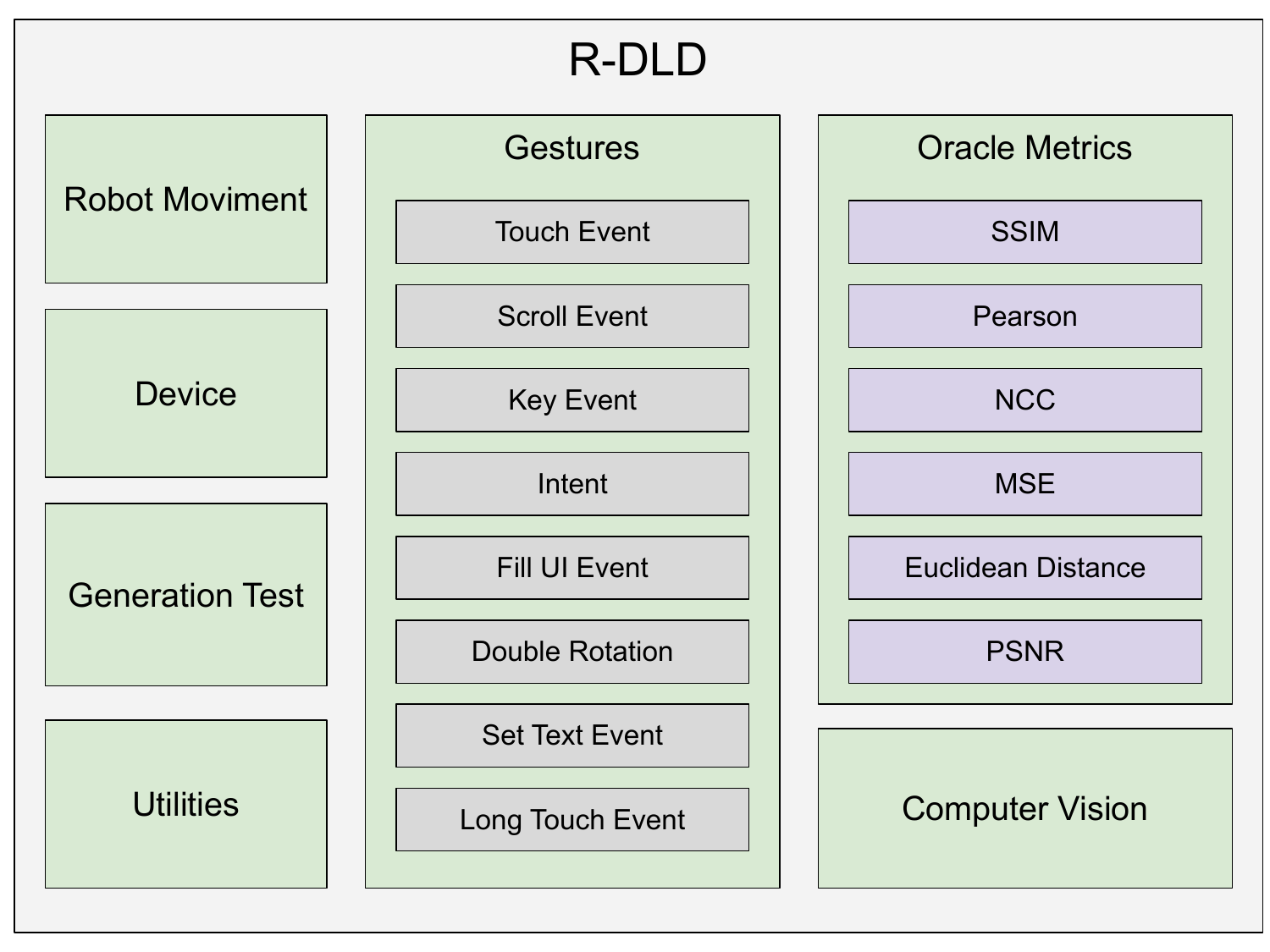}}
    \caption{Architecture of \tname{} non-invasive \label{arq_rdld}}
\end{figure}

The \tname{} features a modular architecture designed to automate the testing process on devices and to ensure efficient detection of data loss (see Figure~\ref{arq_rdld}).

The \textbf{Robot Movement} module is responsible for abstracting the necessary commands to physically control the robot that interacts with the device, ensuring precise execution of gestures and mechanical interaction with the screen.

The \textbf{Gestures} module manages the set of actions and events that represent interactions with the smartphone, including events such as touches, scrolls, text inputs, and screen rotations. This module simulates the behavior of a real user during the tests.

The \textbf{Oracle Metrics} module is responsible for evaluating the test results by utilizing metrics~\cite{imagequality} such as Structural Similarity Index Measure (SSIM), Pearson, Normalized Cross Correlation (NCC), Mean Square Error (MSE), Euclidean Distance, and Peak Signal-to-Noise Ratio (PSNR) to identify potential data loss.

The \textbf{Generation Test} module is tasked with creating sequences of test events in order to ensure that different scenarios are explored for a comprehensive evaluation of the application.

The \textbf{Utilities} module provides scripts and auxiliary tools that facilitate the testing process by optimizing recurring tasks and simplifying the management of automated tests.

The \textbf{Computer Vision} module operates in identifying elements on the device screen to enable the system to recognize elements such as icons, buttons, and input fields for automated interaction.

Finally, the \textbf{Device module} represents information about the device under test.

Each of these components interacts in an integrated manner and forms a robust architecture for non-invasive automated testing.

\subsection{Research Questions}

In order to guide the development and the evaluation of this non-invasive \tname{}, we outline the following research questions.

\myparagraph{RQ4} How does the effectiveness of the non-invasive approach compare to the invasive \tname{} in detecting data loss bugs across Android applications?

\myparagraph{RQ5} What are the primary challenges in implementing a non-invasive testing framework for Android applications?

\myparagraph{RQ6} What metrics and evaluation criteria are most suitable for assessing data loss detection in a non-invasive testing context?

\subsection{Methodology}
\label{sec:methodology_non_invasive}

In order to evaluate the non-invasive \tname{} capability in detecting data loss issues, an experiment was conducted using the same applications tested by the invasive R-DLD version (detailed in Section~\ref{sec:methodology_invasive}).

This experiment was carried out within the non-invasive infrastructure, utilizing a Motorola Edge 40 smartphone running Android 14, equipped with 8 GB of RAM and 256 GB of internal storage. The device features a display resolution of 2,400 x 1,080 pixels and a screen density of 400 dpi. These parameters --- screen resolution and density --- are crucial for correlating the digital camera image with the touch coordinates on the smartphone.

In order to execute the interactions with the device, logs of events generated during the invasive \tname{} experiment was re-used to reproduce the same actions that led to data loss. Given the differences between devices used in the two experiments, particularly concerning screen resolution and density, further calculations were performed to adjust for these variations and to ensure accurate replication of the interactions.

\subsection{Answers to research questions}
\subsubsection*{\textbf{RQ4:} How does the effectiveness of the non-invasive approach compare to the invasive \tname{} in detecting data loss bugs across Android applications?}

To evaluate the effectiveness of the non-invasive \tname{} approach compared to its invasive counterpart in detecting data loss bugs across Android applications, we designed an experiment involving thirty Android applications. These applications had previously exhibited data loss bugs detected by the invasive R-DLD approach.

The experiment involves replaying the sequence of events that led to the detection of data loss in the invasive experiment. Given the exploratory nature of the original experiments, multiple alerts for the same data loss were generated. In order to ensure clarity, we established a distinct set of events for each unique data loss detection. Each application analyzed was limited to a maximum of two distinct data loss detections.
The data loss detection sequence was non-invasively executed three times for each analyzed bug, ensuring consistent and reliable results.

For each test, we recorded:
\begin{itemize}
    \item The number of successful detections out of three attempts.
    \item The time taken to execute the sequence.
    \item The number of events in the sequence.
\end{itemize}

\subsubsection*{Results}

Table~\ref{tab:non_invasive_results} presents the results of the experiment. Column {\em Bug Version\/} shows the identifier of the bug. {\em Time (sec)\/} displays the time in seconds taken to run the tests. And {\em Number of Events\/} shows how many events were used.
The Success Count column indicates the number of successful executions of the non-invasive experiment for each analyzed scenario.

{
\small

\begin{longtable}{lccccc}
\caption{Detection Results for Non-Invasive R-DLD Approach - Detailed View}
\label{tab:non_invasive_results} \\

\toprule
\textbf{Application} & \textbf{App} & \textbf{Bug} & \textbf{Number of} & \textbf{Time} & \textbf{Success} \\
\textbf{Name} & \textbf{Version} & \textbf{Ver.} & \textbf{Events} & \textbf{(sec)} & \textbf{Count} \\
\midrule
\endfirsthead

\toprule
\textbf{Application} & \textbf{App} & \textbf{Bug} & \textbf{Number of} & \textbf{Time} & \textbf{Success} \\
\textbf{Name} & \textbf{Version} & \textbf{Ver.} & \textbf{Events} & \textbf{(sec)} & \textbf{Count} \\
\midrule
\endhead

\midrule
\multicolumn{6}{r}{\textit{Continued on next page}} \\
\endfoot

\bottomrule
\endlastfoot

Activity Manager & 4.1.2003 & 1 & 8 & 46 & 3 \\
Activity Manager & 4.1.2003 & 2 & 14 & 56 & 3 \\
ATimeTracker & 0.51.2 & 1 & 15 & 62 & 3 \\
ATimeTracker & 0.51.2 & 2 & 16 & 65 & 3 \\
Can I Drive & 2000.2.4 & 1 & 10 & 48 & 3 \\
Can I Drive & 2000.2.4 & 2 & 12 & 56 & 3 \\
Chibe & 1.2.2001 & 1 & 9 & 51 & 3 \\
Chibe & 1.2.2001 & 2 & 12 & 44 & 3 \\
DNG Processor & 5 & 1 & 7 & 56 & 3 \\
DNG Processor & 5 & 2 & 9 & 43 & 3 \\
DokuWiki & v0.18 & 1 & 8 & 45 & 3 \\
DokuWiki & v0.18 & 2 & 12 & 59 & 3 \\
EteSync & 2.2.2004 & 1 & 14 & 59 & 3 \\
EteSync & 2.2.2004 & 2 & 16 & 55 & 3 \\
Food Tracker & 1.1.2000 & 1 & 14 & 52 & 3 \\
Food Tracker & 1.1.2000 & 2 & 17 & 67 & 3 \\
Gerberoid & 1.0 & 1 & 7 & 46 & 3 \\
Gerberoid & 1.0 & 2 & 12 & 54 & 3 \\
GetBack GPS & 0.7 & 1 & 15 & 60 & 3 \\
GetBack GPS & 0.7 & 2 & 12 & 56 & 3 \\
Headi & 1.10.2009 & 1 & 8 & 49 & 3 \\
Headi & 1.10.2009 & 2 & 8 & 49 & 3 \\
HTTP Shortcuts & 2.12.2000 & 1 & 8 & 49 & 3 \\
HTTP Shortcuts & 2.12.2000 & 2 & 8 & 48 & 3 \\
Ichaival & 1.1.2001 & 1 & 7 & 46 & 3 \\
Ichaival & 1.1.2001 & 2 & 7 & 46 & 3 \\
Material Files & 1.3.2001 & 1 & 8 & 46 & 3 \\
Material Files & 1.3.2001 & 2 & 10 & 41 & 3 \\
Mensa & 1.5.2005 & 1 & 9 & 50 & 3 \\
Mensa & 1.5.2005 & 2 & 6 & 45 & 3 \\
Missed Notifications & 1.6.5.2.22 & 1 & 9 & 39 & 3 \\
Missed Notifications & 1.6.5.2.22 & 2 & 9 & 47 & 3 \\
Moonlight & 9.10.2001 & 1 & 11 & 50 & 3 \\
Moonlight & 9.10.2001 & 2 & 9 & 43 & 3 \\
Mupen64Plus FZ & 3.0.246 (beta) & 1 & 9 & 44 & 3 \\
Mupen64Plus FZ & 3.0.246 (beta) & 2 & 9 & 43 & 3 \\
Nextcloud Services & 1.0-beta10 & 1 & 8 & 45 & 3 \\
Nextcloud Services & 1.0-beta10 & 2 & 8 & 49 & 3 \\
Panic Trigger & v0.5 & 1 & 15 & 59 & 3 \\
Panic Trigger & v0.5 & 2 & 17 & 76 & 3 \\
Screenshot Tile & 1.14.4 & 1 & 14 & 56 & 3 \\
Screenshot Tile & 1.14.4 & 2 & 12 & 54 & 3 \\
Shorty & 1.14 & 1 & 12 & 54 & 3 \\
Shorty & 1.14 & 2 & 10 & 50 & 3 \\
Squeezer & 2.2.2007 & 1 & 8 & 41 & 3 \\
Squeezer & 2.2.2007 & 2 & 6 & 47 & 3 \\
Stanley & 2.7 & 1 & 7 & 47 & 3 \\
Stanley & 2.7 & 2 & 12 & 56 & 3 \\
Thank You & 5.3.2002 & 1 & 8 & 45 & 3 \\
Thank You & 5.3.2002 & 2 & 10 & 49 & 3 \\
Traductor Softcatalà & 0.92.2 & 1 & 6 & 41 & 3 \\
Traductor Softcatalà & 0.92.2 & 2 & 7 & 43 & 3 \\
Transistor & 4.0.16 & 1 & 6 & 42 & 3 \\
Transistor & 4.0.16 & 2 & 6 & 42 & 3 \\
Vocable Trainer & 2000.7.4 & 1 & 7 & 44 & 3 \\
Vocable Trainer & 2000.7.4 & 2 & 7 & 44 & 3 \\
Werewolf & 1.0.1 & 1 & 10 & 45 & 3 \\
Werewolf & 1.0.1 & 2 & 10 & 45 & 3 \\
Zandy & 1.4.6.1 & 1 & 5 & 36 & 3 \\
Zandy & 1.4.6.1 & 2 & 5 & 38 & 3 \\

\end{longtable}
}

The results demonstrate that the non-invasive R-DLD approach successfully detected data loss in 100\% of the analyzed bug scenarios across all test repetitions (Success Count = 3/3 for each case).

The high detection rate demonstrates the robustness of our non-invasive methodology, which was progressively strengthened by identifying and addressing key factors that initially interfered with the results. Throughout the experiments, we were able to mitigate several challenges, such as:

\begin{itemize}
\item Variability in camera angles that initially affected computer vision accuracy;
\item Minor delays between robotic gestures and screen updates that impacted synchronization;
\item Subtle UI changes made harder to detect due to lighting conditions or screen reflections.
\end{itemize}

By refining gesture timing, calibrating lighting conditions, and improving computer vision models, we enhanced the reliability of our detections. These improvements were essential to ensure consistent and accurate results in a non-invasive setup.

\begin{tcolorbox}[top=4pt,left=2pt,right=2pt,bottom=4pt] \textbf{Response to RQ4:} The non-invasive \tname{} approach demonstrated substantial effectiveness, reaching up to 100\% detection of data loss bugs. Its robustness was progressively achieved by identifying and mitigating critical factors that interfered with results, such as synchronization delays, suboptimal camera angles, and lighting inconsistencies.

Overall, the non-invasive \tname{} compares favorably to its invasive counterpart by offering a realistic, scalable, and non-intrusive solution for detecting data loss bugs in Android applications. \end{tcolorbox}

\subsubsection*{\textbf{RQ5:} What are the primary challenges in implementing a non-invasive testing framework for Android applications?}

The implementation of a non-invasive testing framework for Android applications introduces several significant challenges. These challenges stem primarily from the framework first principles, which is to avoid any interference with the application or operating system. In order to achieve fully non-invasive testing, \tname{} relies on external devices, such as cameras and robotic actuators, to automate interactions and monitor application behavior. During the initial stages of the implementation, several of these challenges manifested as recurrent execution failures or unreliable detections, motivating iterative refinement and calibration of the framework. Below, we outline the primary difficulties encountered in this approach.

\myparagraph{Computer Vision Reliability}
The use of computer vision to detect interface elements introduces complexities related to accuracy and adaptability. The framework must consistently recognize various UI components such as icons, buttons, and input fields under diverse conditions. Variations in screen resolution, interface layouts, color schemes, and themes can affect detection accuracy. Additionally, changes in lighting conditions or screen glare may impair image capture quality, leading to errors in identifying actionable elements.
In early executions, such factors caused a non-negligible portion of misdetections, particularly in scenes with dynamic content or reflective surfaces. To mitigate these issues, the vision pipeline was progressively refined through camera repositioning, lighting calibration, and adjustment of detection thresholds, improving robustness against visual noise and distortions.

\myparagraph{Synchronization Between Analysis and Interaction}
Synchronizing computer vision analysis with physical interactions is another critical challenge. Once the system identifies an interface element, it must ensure that the robotic arm performs the corresponding action accurately and at the correct time. Any delay or mismatch between detection and interaction can lead to failed test execution and potentially compromise test validity.
Initial experiments revealed occasional timing mismatches between visual recognition and physical actuation, especially in screens with delayed rendering or asynchronous UI updates. These issues were mitigated by introducing adaptive waiting strategies and explicit synchronization points between perception and action.

\myparagraph{Physical Simulation of Complex Interactions}
Simulating human-like interactions using a mechanical system presents unique difficulties. Complex actions, such as text input, scrolling, and long presses, require precise calibration of touch pressure, duration, and movement speed. For instance, typing involves a sequence of well-timed taps at specific coordinates, while scrolling requires smooth, directional swipes.
Before calibration, minor deviations in pressure or trajectory occasionally resulted in incomplete or unintended interactions. The robotic system was iteratively calibrated to ensure consistent execution across repeated runs, accounting for touchscreen sensitivity and hardware tolerances.

\myparagraph{Event Adaptation Without Internal Access}
One of the core constraints of non-invasive frameworks is the lack of access to internal APIs or system instrumentation. As a result, traditional internal events—such as sending Android intents\footnote{An intent is a message that requests an action from an app component.} or simulating system button presses—must be adapted to external equivalents. This adaptation often involves identifying visual cues and performing corresponding touch interactions.
Such adaptations were observed to be sensitive to UI changes across application versions or device configurations, requiring manual validation and occasional adjustment of visual mappings.

\myparagraph{Monitoring Application State and Data Integrity}
Monitoring whether the application remains active and verifying the integrity of data across different states (e.g., after orientation changes) is particularly complex without internal access. The framework relies on image comparisons to detect state transitions and identify potential data loss. However, distinguishing between meaningful changes (such as data loss) and inconsequential variations (such as minor UI adjustments or animations) requires sophisticated image processing techniques.
During initial evaluations, some benign visual variations were incorrectly flagged as data loss, reinforcing the need for careful metric selection and threshold tuning.

\begin{tcolorbox}[top=4pt,left=2pt,right=2pt,bottom=4pt]
\textbf{Response to RQ5:} The implementation of a fully non-invasive testing framework revealed three primary challenges: (i) achieving reliable synchronization between visual analysis and robotic actuation, (ii) exercising application behaviors through external stimuli without internal system access, and (iii) monitoring application state and data integrity using visual information alone. These challenges were initially reflected in recurrent execution failures and false detections, which were progressively mitigated through calibration, synchronization strategies, and refinement of the vision-based oracle. Addressing these challenges is essential to ensure the robustness and accuracy of non-invasive testing approaches.
\end{tcolorbox}

\subsubsection*{\textbf{RQ6:} What metrics and evaluation criteria are most suitable for assessing data loss detection in a non-invasive testing context?}

In a non-invasive testing context, the evaluation of data loss must rely on external observations, specifically through the analysis of images captured by an external camera. Unlike invasive methods, which access internal system data or APIs, the non-invasive approach ensures that the application behavior is preserved (as no interference is made on the device). Given this constraint, computer vision techniques become essential for detecting discrepancies between screen states before and after a behavioral preserving interaction (like double rotation). Once such a discrepancy is detected, a data loss issue is found.

The use of external images introduces variability due to environmental factors such as lighting, reflections, and camera alignment. Therefore, robust and adaptable image comparison metrics are required to accurately identify differences that signify data loss while disregarding irrelevant variations (e.g., minor lighting shifts or perspective distortions). Metrics must be sensitive enough to detect substantial differences such as the disappearance of data or of a UI element while being resilient to superficial changes.

To address these requirements, a combination of quantitative metrics was employed to assess structural integrity, statistical correlation, and pixel-wise differences, thus ensuring a comprehensive evaluation of the images.

\subsubsection*{Experiment with Android Applications}
In order to justify the choice of metrics, an experiment was conducted involving four Android applications subjected to orientation changes. For each app, images of the interface were captured before and after a double rotation using an external camera. The objective was to determine whether data loss occurred by analyzing the images with the proposed metrics.

\subsubsection*{Experimental Setup}
For this experiment, four Android applications --- App1, App2, App3, and App4 --- were evaluated under scenarios designed to simulate real-world usage conditions. Each scenario involved a non-invasive approach where the application was opened, specific actions were performed to modify its initial state, and a double rotation of the device was executed (from portrait to landscape and back to portrait). The selected actions targeted application states known to be susceptible to data loss as well as states where no data loss was expected. This approach aimed to assess how the chosen metrics would behave across different application conditions.

The potential effects of a double rotation were captured by screenshots taken before and after the double rotation using an external camera. The comparison between these images was conducted using six computer vision metrics~\cite{imagequality}: Structural Similarity Index (SSIM), Pearson Correlation Coefficient, Normalized Cross-Correlation (NCC), Mean Squared Error (MSE), Euclidean Distance, and Peak Signal-to-Noise Ratio (PSNR). These metrics were selected to ensure a comprehensive and robust evaluation of image similarity and to accurately detect instances of data loss.

To better understand how these metrics contribute to the classification of image pairs, it is important to briefly describe each one. The Structural Similarity Index (SSIM) measures visual similarity by comparing structural information, luminance, and contrast; values closer to 1 indicate higher similarity.
The Pearson Correlation Coefficient evaluates the linear correlation between pixel intensities of two images, where values near 1 suggest strong similarity.
The Normalized Cross-Correlation (NCC) also assesses similarity through correlation, but is normalized to reduce the influence of lighting variations.
The Mean Squared Error (MSE) quantifies the average squared difference between corresponding pixels; lower values represent higher similarity.
Likewise, the Euclidean Distance reflects the overall pixel-wise difference between images, with smaller distances indicating greater similarity.
Finally, the Peak Signal-to-Noise Ratio (PSNR), measured in decibels (dB), compares the maximum signal strength to the noise introduced by differences; higher PSNR values imply better similarity.
By applying predefined thresholds to each metric, the image pairs were classified as \textit{No loss} or \textit{With loss}, thus enabling the identification of potential data loss.

Our analysis focused on comparing each pre- and post-rotation image pair using the specified metrics. Results were then classified based on predefined thresholds, as detailed in Table~\ref{tab_results}.

\begin{table}[htb]
\caption{Results for data loss detection.}
\label{tab_results}
\centering
\begin{tabular}{lcccccc}
\toprule
\textbf{App} & \textbf{Scenario} & \textbf{SSIM} & \textbf{MSE} & \textbf{PSNR} & \textbf{Euclidean} & \textbf{Classification} \\
 & & & & \textbf{(dB)} & \textbf{Distance} & \\
\midrule
App1 & No loss      & 0.99  & 2.89          & 38.49     & 24813      & Correct \\
App1 & With loss    & 0.65  & 56.80         & 11.44     & 50020     & Correct \\
App2 & No loss      & 0.97  & 5.65          & 40.39     & 46893      & Correct \\
App2 & With loss    & 0.43  & 84.94         & 15.71     & 74372     & Correct \\
App3 & No loss      & 0.78  & 51.04         & 29        & 1050     & \textbf{Incorrect} \\
App3 & With loss    & 0.53  & 70.59         & 9.42      & 55895     & Correct \\
App4 & No loss      & 0.99  & 5.02          & 40.92     & 72185      & Correct \\
App4 & With loss    & 0.45  & 129.75        & 17.89     & 77571     & Correct \\
\bottomrule
\end{tabular}
\end{table}

\subsubsection*{Discussion of Results}
The results demonstrate that the set of metrics was effective in identifying all scenarios with data loss and correctly classified the images as \textit{No loss} or \textit{With loss}. This highlights the metrics capability to detect significant interface changes caused by data persistence failures after screen rotation.

However, one false positive was observed in the data loss-free scenario of App3. Despite the absence of data loss, the image was classified as \textit{With loss}. This discrepancy is attributed to the presence of an active animation in the interface at the moment of capture, which slightly altered the SSIM and PSNR values and impacted the final classification.

This result underscores an inherent challenge of the non-invasive computer vision-based approach: dynamic elements, such as animations, can introduce sufficient visual variations to be mistakenly interpreted as data loss.

\begin{tcolorbox}[top=4pt,left=2pt,right=2pt,bottom=4pt]
\textbf{Response to RQ6:} The most suitable metrics for assessing data loss detection in a non-invasive context are those derived from computer vision techniques, such as SSIM, Pearson Correlation, NCC, MSE, Euclidean Distance, and PSNR. These metrics provide a comprehensive and quantitative evaluation of image similarity and dissimilarity, which is essential when internal data access is restricted. The simulated experiment with four Android applications demonstrates that these metrics can robustly and accurately identify instances of data loss, thereby validating their effectiveness in non-invasive testing frameworks.
\end{tcolorbox}

\section{Threats to Validity}
\label{sec:threats}

We analyze threats to the validity of our non-invasive \tname{} study according to commonly adopted validity dimensions in empirical software engineering research.

\subsection{Internal Validity}

\textbf{Device Variability.} The experimental evaluation was conducted using a single smartphone model (Motorola Edge 40). Variations in screen resolution, pixel density, touch sensitivity, or hardware configurations across devices may influence the precision of physical interactions and the perception of visual changes, potentially affecting reproducibility.

\textbf{Touch Interaction Precision.} Despite the use of a robotic system to ensure repeatable interactions, mechanical inaccuracies, calibration drift, or minor deviations in touch pressure and positioning may still occur. Such effects are inherent to physical interaction-based testing and may be amplified when interacting with small, densely packed, or dynamically positioned UI elements.

\textbf{Environmental Factors.} The non-invasive oracle relies on images captured by an external camera, making it sensitive to environmental conditions such as lighting variations, reflections, shadows, and camera positioning. Although calibration and controlled setup procedures were applied, residual environmental noise may still affect image quality and metric computation.

\subsection{External Validity}

\textbf{Generalizability to Other Devices.} The proposed approach was validated on a specific device configuration. Its effectiveness on devices with different screen characteristics, form factors, operating system versions, or hardware sensors may vary and requires further investigation.

\textbf{Application Diversity.} The evaluated scenarios may not fully cover the diversity of interaction patterns, UI designs, and lifecycle behaviors present in the Android ecosystem. Applications with highly dynamic layouts, custom rendering pipelines, or unconventional interaction models may pose additional challenges to non-invasive detection.

\textbf{Scalability.} The reliance on robotic hardware and external sensing introduces practical constraints related to setup time, hardware availability, and execution throughput. However, these constraints are practical rather than methodological and do not limit the conceptual applicability of the proposed approach, which can be instantiated using alternative robotic platforms or hybrid execution strategies.

\subsection{Construct Validity}

\textbf{Metric Sensitivity.} The selected image similarity and dissimilarity metrics (e.g., SSIM, MSE, PSNR) may not capture all manifestations of data loss, particularly when visual changes are subtle, localized, or partially occluded by dynamic content.

\textbf{False Positives Due to Dynamic Content.} Dynamic UI elements such as animations, loading indicators, or transient visual effects may introduce differences between images that are unrelated to data loss. Despite mitigation strategies, distinguishing intentional visual changes from persistence-related failures remains a fundamental challenge for vision-based, non-invasive oracles.

\subsection{Conclusion Validity}

\textbf{Experimental Scope.} The conclusions drawn in this study are based on the evaluated scenarios and configurations within the current experimental scope. While the results demonstrate the feasibility and effectiveness of fully non-invasive data loss detection, broader empirical validation would further strengthen the generality of the findings.

\textbf{Result Interpretation.} The classification of image pairs as indicating data loss or no loss relies on predefined metric thresholds. Variations in these thresholds or alternative metric combinations may influence classification outcomes, particularly in borderline cases.

\section{Related Work}
\label{sec:related}

This section describe related work divided into two categories: data loss testing and the use of robots for smartphone testing. In addition, we discuss how assumptions made by recent automated analysis approaches impact their applicability under modern Android security constraints, highlighting the need for fully non-invasive testing solutions.

\subsection{Testing for data loss detection}

Zaeen \etal{}~\cite{quantum} introduce QUANTUM, an automatic test case generator exploring GUIs in mobile apps. They selected 106 reproducible bugs from 13 applications to identify opportunities for automatic test case generation. Each bug was manually categorized to identify the type of oracle that could be used and grouped into categories.
It generated 60 tests, unveiling 22 bugs, emphasizing GUI failures and also addressing data loss during the activity lifecycle exploration.

Amalfitano \etal{}~\cite{orientation} conducted two blackbox experiments with a non-invasive approach, aiming to identify GUI failures (data losses) through orientation changes on real devices.
The first experiment found 439 GUI failures among 68 applications.
The second experiment assessed interface failure in large company applications. Ten applications were evaluated and revealed 140 flaws.
Both experiments involved manual detection, checking for screen changes after double rotation.

Riccio \etal{}~\cite{alaric} present ALARic, a tool that uses dynamic exploration techniques over particular events like double orientation change and semi-transparent activity intent.
ALARic tested 15 apps and revealed 106 True Bugs, emphasizing the efficacy of double orientation in exposing an activity lifecycle issue.

As already described at Section~\ref{sec:dld}, Riganelli \etal{}~\cite{DLD} developed the Data Loss Detector (DLD)
to identify data loss on Android devices using
ADB (Android Debug Bridge) commands to simulate device interaction.
The main benefits of using DLD were the blackbox approach and the automatic test generation, which employed an exploratory strategy to cover the activities and an interaction strategy to change default element values.

Guo \etal{}~\cite{DetectingFixDataloss, iFixDataloss} present iFixDataloss, a tool combining static and dynamic analysis for data loss detection and correction. For each application's activity, predefined tests and events covering various data loss scenarios are executed. When a data loss problem is encountered,
the tool uses a model to generate a correction patch. After creating the patches for each variable, a new verification is performed on the corrected activities to check for any remaining data loss problems or if the corrections caused any crashes.

Zhou and Song~\cite{DDLDroid} propose DDLDroid, a static analysis approach to efficiently detect data loss in Android applications caused by activity restarts or app relaunches. The tool constructs a Save-Restore Bipartite Graph (SRBG) to correlate variables that should be saved (before the activity is destroyed) with those that should be restored (after recreation), reducing false positives by linking data only to mutable interface widgets.
DDLDroid analyzes data flows using taint analysis (based on FlowDroid) to verify whether values are correctly stored and retrieved. Zhou and Song tested 66 applications and their tool detected 302 real issues (180 of which were previously unknown). They achieved an accuracy of 69–92\% and an average analysis time of 66 seconds per app, which outperformed both static (LiveDroid) and dynamic (DLD, iFixDataloss) techniques in terms of coverage and efficiency.

Despite their effectiveness, the approaches described above rely on access to internal application artifacts, system-level instrumentation, or debugging interfaces to generate events or evaluate test outcomes. As a result, they are inherently invasive to some degree and may not be applicable in scenarios where such access is restricted by modern Android security mechanisms, proprietary constraints, or deployment settings. These limitations motivate the investigation of testing strategies that operate exclusively through external observation and physical interaction with real devices.

Despite their effectiveness, the approaches described above rely on access to internal application artifacts, system-level instrumentation, or debugging interfaces to generate events or evaluate test outcomes. As a result, they are inherently invasive to some degree and may not be applicable in scenarios where such access is restricted by modern Android security mechanisms, proprietary constraints, or deployment settings.

Recent advances in Android application analysis have explored the use of machine learning and deep learning techniques to assess application behavior, security, and quality attributes under controlled conditions. For instance, Wajahat \etal{}~\cite{deep_learning_android, android_malware} propose deep learning–based schemes for Android analysis that leverage static features, runtime metrics, or performance indicators to achieve high detection accuracy. While these approaches demonstrate promising results within their respective domains, they inherently assume access to internal application artifacts, execution traces, or system-level instrumentation. Consequently, their applicability is constrained in realistic settings where modern Android security mechanisms restrict introspection, instrumentation, or privileged access.

These limitations motivate the investigation of testing strategies that operate exclusively through external observation and physical interaction with real devices, providing a natural transition to robotic and vision-based testing approaches discussed next.
\subsection{Use of robots for smartphone testing}

Robots are widely used for many repetitive tasks. Interest in using them in the context of mobile device testing has been growing recently~\cite{Maciel2022smsRoboticTesting}.
Banerjee \etal{}~\cite{JitterReduction, FaceAuthentication, RecognitionFace, ImageRectification, rastreamento} employed robotic testing to simulate real-world user movements. This methodology proved instrumental in algorithm comparison across diverse user scenarios, mitigating the influence of human errors. The use of robots ensures a controlled environment for systematic algorithm evaluation, reduced manual testing, and improved efficiency and scalability.

K. Mao \etal{}~\cite{AxizBlackBoxAutomation} presented the Axiz tool, a robotic test generator for mobile applications using a real device in a black-box testing approach. Som common points between Axiz and \tname{} include the use of a robot to execute tests, the utilization of the device cyber-physical interface, and the automatic test generation. However, in order to create efficient test cases, the Axiz tool requires a predefined test suite to generate a realistic model. This may lead to two issues: biases can be introduced by the lack of test diversity, and biases can be introduced by the testing team programming tendencies. \tname{} generates realistic tests without the need to access a test suite, as it uses DLD to identify activity elements and their possible combinations in order to generate random events that adhere to these requirements.

Qian \etal{}~\cite{RoScript} presented the RoScript tool, a script-based robotic testing system employing a non-intrusive approach for GUI testing on touch-screen devices.
Unlike intrusive approaches that obtain GUI information through access to the device operating system, RoScript uses computer vision to identify GUI elements and states. It interacts with the device using the cyber-physical interface. This process differs from traditional approaches that use installed apps on the SUT in order to record these steps.

Craciunescu \etal{}~\cite{RobotDedicated} introduced a portable, low-cost robot developed for testing mobile devices with resistive and capacitive touch screens. By employing image processing techniques, it can provide feedback on executed actions and remains robust in locating elements on the screen even with device repositioning.

Juang and Cheng~\cite{characterRecognition} employed computer vision and a robotic arm to conduct tests on smartphones with the aim of creating a robotic system that accepts a test case and executes actions similar to a human on a device.

Vermaa \etal{}~\cite{MultiTouchArduino} presented a low-cost robot that allows for actions on a smartphone using the touch screen, constructed with a Cartesian coordinate design using an Arduino board, two Nema 17 stepper motors, and few other components.

Yu \etal~\cite{RoboTest} propose RoboTest, a non-intrusive GUI testing approach based on robotic arms and computer vision. The framework employs adaptive algorithms to detect screens and widgets across devices with varying resolutions, along with a 4-degree-of-freedom (4-DOF) robotic arm to realistically simulate human interactions. A Proximity-Oriented Path (PoP-guided) exploration strategy minimizes the robotic arm movement time to enhance efficiency. RoboTest also introduces a GUI comparison mechanism between devices with regular and irregular screens, enabling the detection of compatibility bugs that intrusive methods fail to identify. In an evaluation with 20 mobile applications, RoboTest outperformed tools such as Monkey and VTest in code coverage and fault detection. It identified 13 compatibility bugs. A case study on the XIUOS embedded system further demonstrated its applicability in constrained environments.

While these robotic approaches significantly improve realism during test execution, most of them still depend on internal observation mechanisms—such as screenshots obtained via system access, accessibility services, or extracted GUI hierarchies—to implement their test oracles. Consequently, they remain partially invasive, as correctness assessment relies on privileged internal information rather than purely external perception. In contrast, \tname{} combines robotic execution with a purely vision-based oracle, enabling fully non-invasive data loss detection without requiring access to internal system interfaces.

\section{Conclusion and Future Work}
\label{sec:conclusion}

This work introduces \tname{}: an automated testing framework leveraging industrial robotics to detect data loss in Android applications in a fully non-invasive way. Unlike previous approaches~\cite{iFixDataloss, alaric, DLD}, our method eliminates the need for direct access to the device operating system, APIs, or application modifications. By employing physical interaction such as mechanical touch and screen rotations, our framework replicates real user interactions and captures the realism of actual usage conditions while ensuring a fully non-invasive testing process.

Rather than replacing existing lightweight or software-based solutions, the proposed framework is intended to complement them by enabling data loss detection in scenarios where system-level access, instrumentation, or internal observation mechanisms are restricted or unavailable.

The redesigned non-invasive oracle plays a central role in this evolution. It enables the detection of data loss solely through external visual evidence, comparing pre- and post-interaction screens to infer whether user data was lost. Experiments reproducing previously reported data loss scenarios demonstrated that \tname{} successfully identified all true data loss cases while also revealing challenges related to false positives caused by transient or animated UI elements. These results highlight both the effectiveness of fully non-invasive visual oracles and the inherent complexity of distinguishing persistence failures from legitimate dynamic UI behavior.

Future work will focus on improving the accuracy and scalability of the framework. We plan to refine the vision-based oracle to better discriminate between intentional UI changes and data loss events, thereby reducing false positives. In addition, we aim to investigate alternative robotic platforms and hybrid execution strategies to improve accessibility and scalability without altering the conceptual foundations of the approach. We also intend to extend the experimental validation to a broader range of devices and application scenarios, improve the exploration of orientation-locked activities, and integrate machine learning models to support the automatic classification of true and false data loss reports.

Overall, \tname{} represents a significant step forward toward fully non-invasive, realistic, and automated testing of mobile applications. By explicitly embracing the trade-offs between realism and scalability, the proposed approach establishes a foundation for future research on robotic testing frameworks and vision-based oracles that target classes of defects unreachable by traditional automated testing techniques.

\section*{Artifacts Availability}
\label{sec:data}
In order to facilitate independent verification and replication, our artifacts are available in our replication package~\cite{zenode_repository}.

\section*{Acknowledgements}

This work was supported by the research and innovation cooperation project between Softex (funded by the Ministry of Science, Technology, and Innovation through Law 8.248/91 in the scope of the National Priority Program) and CIn-UFPE, developed within the CRIAR project; and by the Brazilian National Council for Scientific and Technological Development (CNPq) under grant 315765/2023-2.

\balance
\bibliographystyle{plain}
\bibliography{bibliofastazi}

\end{document}